\documentclass[a4paper,11pt]{article}

\usepackage{amsmath,amssymb,color,graphicx}
\usepackage{titlesec}
\usepackage[titletoc,title]{appendix}
\usepackage{amsthm,mathrsfs,booktabs}
\usepackage[numbers,sort&compress]{natbib}
\usepackage[colorlinks=true,linkcolor=blue,citecolor=blue,urlcolor=blue]{hyperref}

\usepackage{amsfonts}
\newcommand{\hoch}[1]{$\, ^{#1}$}
\newcommand{\scri}{\mathscr{I}^+}
\newtheorem{theorem}{Theorem}
\newtheorem{lemma}{Lemma}
\newtheorem{corollary}{Corollary}

\newcommand{\secname}{Appendix}
\makeatletter\@namedef{b@REVTEX42Control}{}\@namedef{b@apsrev42Control}{}\makeatother

\begin{document}

\begin{center}
{\Large {\bf Sharp Bounds on Violations of Weak Cosmic Censorship\\ by Quantum Negative Energy}}

\vspace{20pt}

H. Khodabakhshi\hoch{1*}

\vspace{10pt}

{\it \hoch{1}Center for Joint Quantum Studies and Department of Physics,\\
	School of Science, Tianjin University, Tianjin 300350, China }
\medskip

\vspace{40pt}

\underline{ABSTRACT}
\end{center}

We determine when quantum negative energy lets light escape a near-extremal charged black hole, challenging weak cosmic censorship. We consider a two-dimensional conformal field theory of central charge $c$ obeying the sharp quantum energy inequality. In charged Vaidya spacetime, light from arbitrarily small radii escapes if and only if the entropy above extremality is below $c/24$ at leading order. With radiation in a Jackiw--Teitelboim throat, we prove no ray at or inside the extremal radius escapes if the incoming field starts in vacuum. The physical decay rate is the smallest that prevents it.

\vfill
\hoch{*}h\_khodabakhshi@tju.edu.cn

\thispagestyle{empty}
\pagebreak

\tableofcontents
\addtocontents{toc}{\protect\setcounter{tocdepth}{2}}

\section{Introduction}\label{sec:intro}
Weak cosmic censorship holds that spacetime singularities are hidden behind event horizons, so that no signal from them reaches future null infinity~\cite{Penrose1969,Wald1984}. A standard test is a gedanken experiment in which matter is dropped into a nearly extremal black hole~\cite{Wald1974,Hubeny1999,SorceWald2017}. Thermodynamic versions of this test at fixed conserved charges are governed by the entropy slope at extremality, $W=(\partial S/\partial T)_{T=0}$~\cite{Wu2024,LuWuLu2025}. Such arguments assume classical energy conditions, which quantum fields can violate by carrying negative energy~\cite{KontouSanders2020}.

Ford and Roman pointed out that a flux of negative energy can lower the mass of a charged black hole below its extremal value, and they asked whether distant observers could then briefly see the interior, a ``cosmic flash''~\cite{FordRoman1990,FordRoman1992}. Quantum energy inequalities (QEIs)~\cite{FordRoman1999,FewsterLectures} limit the negative energy that a field can carry, and for a flux of finite duration they require it to be compensated by positive energy. As a direct consequence, in the charged Vaidya model with the QEI as the only constraint, a black hole that is initially subextremal is also subextremal at the end of the flux, with a final mass at least as large as its initial mass. Thus a comparison of the initial and final states cannot tell whether a flash occurred. The real question is whether light escapes in between. This requires following the light through the whole history of the flux and asking which histories quantum field theory allows. The original work bounded the drop of the mass below extremality and its duration~\cite{FordRoman1990,FordRoman1992}; here we ask the causal question.

In this Letter we answer this question at leading order near extremality for a two-dimensional conformal field theory. First, if the sharp QEI is the only constraint on the ingoing flux, light originating arbitrarily close to the singular boundary of the prescribed charged Vaidya spacetime can escape if and only if the energy $E$ above extremality satisfies the equivalent conditions
\begin{equation}
E\,W<\frac{c^2}{1152},\qquad S-S_{\rm ext}<\frac{c}{24},\qquad T<\frac{c}{24W} .
\label{eq:qeionly}
\end{equation}
Here $S$ and $T$ are the entropy and temperature of the black hole, $S_{\rm ext}$ is the extremal entropy and $c$ is the central charge. We derive Eq.~\eqref{eq:qeionly} below and prove it in full in Appendix~\ref{s:thresholds}. Second, we include the radiation of the same field in a transparent Jackiw--Teitelboim (JT) throat with outgoing modes in the Poincar\'e vacuum. If the incoming field starts in its vacuum, every ray initially at or inside the semiclassical extremal radius remains confined for any subsequent pulse satisfying the QEI, provided that the initial excess energy is positive. We also determine the complete escape boundary for later launches. Finally, we show that the physical decay rate of the black hole equals the critical rate: in scaled units both are $1/2$, which is the smallest constant rate that prevents escape for all vacuum-prepared launches at or inside the extremal radius. At leading order the black hole enters only through $W$, so the scaled results apply to spherically symmetric near-extremal black holes whose near-horizon dynamics admits the same JT description and satisfies the same matter and boundary conditions.

The second result is related to quantum focusing. Wall derived the conformal-vacuum entropy relation on a perturbed causal horizon~\cite{Wall2012}. Quantum trapping and focusing were developed in Refs.~\cite{Wall2013,BoussoQFC2016}. Almheiri, Mahajan and Maldacena used focusing in JT gravity to exclude escape from a quantum extremal surface~\cite{AMM2019}, and Franken and Rondeau treated conformal vacua directly in semiclassical JT gravity~\cite{FrankenRondeau2024}; see also Refs.~\cite{Matsuo2023,Franken2026}. These works establish the focusing relation for conformal vacua. We address a different question: for a given launch event, does any incident pulse allowed by the sharp flux inequality~\cite{FewsterHollands2005} let the ray escape in the throat dynamics~\cite{FabbriNN2000,AlmheiriPolchinski2015,EMV2016}? Answering this requires exclusion bounds valid for every admissible pulse and explicit constructions on the escaping side. Unlike Gralla's analysis of a collapsing shell~\cite{Gralla2025,GrallaErratum}, we prescribe the interior and do not model its formation. Our results show under what conditions negative energy lets light escape from such an interior. We set $G=\hbar=k_B=1$.

\section{Near-extremal black holes}\label{sec:setup}
Consider a spherically symmetric near-extremal black hole of fixed charge whose near-horizon dynamics admits a JT description, and let $E$ be its energy above extremality. To leading order near extremality, with $S=S_{\rm ext}+WT$, the first law $dE=T\,dS$ gives $E=\frac12WT^2$. The Schwarzian description of the JT throat has $E=2\pi^2CT^2$~\cite{AlmheiriPolchinski2015,EMV2016,MSY2016}, where $C$ is the coefficient of the Schwarzian action. Equating the two expressions fixes $C$:
\begin{equation}
E=\tfrac12WT^2,\quad S-S_{\rm ext}=WT,\quad C=\frac{W}{4\pi^2}.
\label{eq:thermo}
\end{equation}
With ingoing null matter the metric of the throat is the AdS$_2$--Vaidya solution~(Appendix~\ref{j:eqs}), up to a constant factor,
\begin{equation}
ds_2^2=-(\rho^2-2\mu)\,dv^2+2\,dv\,d\rho,\qquad \mu(v)=\frac{E(v)}{C},
\label{eq:throat}
\end{equation}
where $v$ is the advanced time of a distant observer. Outgoing radial light obeys $d\rho/dv=\rho^2/2-\mu$, and every other future-directed causal curve from the same event remains at smaller $\rho$ at the same value of $v$.

The matter is described by a two-dimensional conformal field theory with central charge $c$ that propagates freely in the radial direction. Such modes arise in dilaton gravity~\cite{CGHS1992} and as lowest-Landau-level fermions around magnetically charged black holes~\cite{Maldacena2021,MMP2023}. Let $j(v)$ be the mean incident energy flux, which we take to be smooth and of compact support. It obeys the sharp QEI of Fewster and Hollands~\cite{FewsterHollands2005} (see also Refs.~\cite{Flanagan1997,Fewster2004}): for every real, smooth, compactly supported $g$,
\begin{equation}
\int\big[K\,g'(v)^2+j(v)\,g(v)^2\big]\,dv\ \ge\ 0,\qquad K=\frac{c}{12\pi}.
\label{eq:qei}
\end{equation}
In terms of the dimensionless time $\tau$, position $x$, excess energy $m$ and flux $J$,
\begin{equation}
\tau=\frac{Kv}{C},\quad x=\frac{C\rho}{K},\quad m=\frac{CE}{K^2},\quad J=\frac{C^2j}{K^3},
\label{eq:units}
\end{equation}
outgoing light obeys
\begin{equation}
\dot x=\frac{x^2}{2}-m ,
\label{eq:ray}
\end{equation}
where a dot denotes $d/d\tau$. A static black hole has horizons at $x_\pm=\pm\sqrt{2m}$, and Eq.~\eqref{eq:thermo} gives $EW=c^2m/36$ and $S-S_{\rm ext}=c\,x_+/6$. We say that light escapes if it leaves the throat, that is, if $x\to\infty$ at a finite time.

Our worked example is the Reissner--Nordstr\"om black hole of charge $Q>0$, for which $W=4\pi^2Q^3$, $C=Q^3$ and, in Step~1, $x=(r^2-Q^2)/(2K)$. With an ingoing flux, the full geometry is described by the charged Vaidya metric~\cite{BonnorVaidya1970}, which continues the throat inward to a timelike singular boundary at $r=0$ and outward to future null infinity $\scri$. The throat description is valid at leading order in $K/Q^2$, and the threshold~\eqref{eq:qeionly} reads $M-Q<c^2/(4608\pi^2Q^3)$.

The QEI can be characterized as follows. In the variables~\eqref{eq:units} it reads $\int(\dot g^2+J\,g^2)\,d\tau\ge0$. For a compactly supported flux, this inequality holds if and only if the solution of $\ddot u=J\,u$ with $u=1$ before the pulse remains positive for all $\tau$~(Appendix~\ref{s:riccati}). Writing $w\equiv-\dot u/u$,
\begin{equation}
J=w^2-\dot w ,
\label{eq:riccati}
\end{equation}
and conversely every smooth $w$ that vanishes in the far past defines a flux that obeys the QEI, because $\dot g^2+(w^2-\dot w)g^2=(\dot g+wg)^2-(wg^2)^{\boldsymbol\cdot}$ and the last term integrates to zero. We restrict to choices of $w$ for which $J$ has compact support; $w$ itself need not. After the pulse $u$ is positive and affine, so $w\le0$ and $w\to0$. Within these conditions, the function $w(\tau)$ is thus a free control: choosing it amounts to choosing the flux. The QEI is a property of the field~\cite{FewsterHollands2005}, not an assumption made to preserve cosmic censorship. The mean flux of every physical state obeys it, but a flux that obeys it need not be the mean flux of any physical state. To demonstrate escape we therefore use explicit states: vacua transformed by a smooth diffeomorphism $U(\tau)$ of the line that is the identity outside a compact set, with mean flux $J=-\frac12\{U,\tau\}$, where braces denote the Schwarzian derivative~\cite{FewsterHollands2005}~(Appendix~\ref{s:states}).

\section{Step 1: the quantum energy inequality alone}\label{sec:step1}
\begin{figure}[!htb]
\centering
\includegraphics[width=0.6\textwidth]{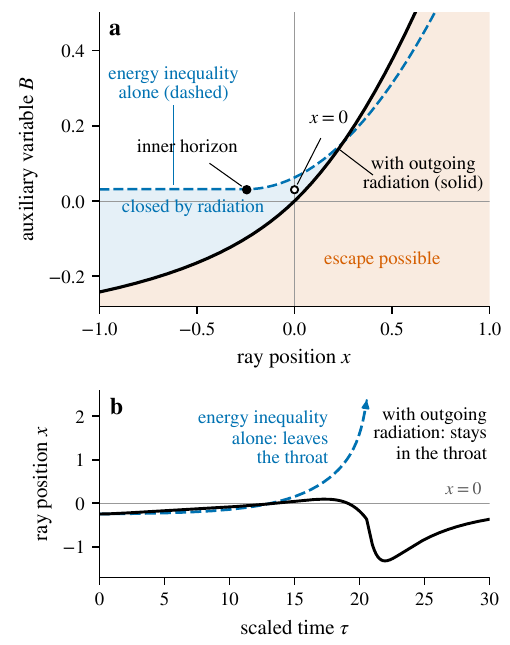}
\caption{(a) Escape is possible below each boundary and excluded on it and above it, in the plane of ray position $x$ and $B=m+w$. The dashed curve gives the model with the energy inequality alone (Step~1) and the solid curve the radiating throat (Step~2). The filled and open circles mark the inner horizon and the $x=0$ surface, respectively, for the initial black hole with excess energy $\eta=0.03$. (b) For the same incident flux $J(\tau)$, $\eta=0.03$ and $x_0=-\sqrt{2\eta}-10^{-3}$, the dashed ray exits and the solid ray turns back at $x\simeq0.0963$. Each model measures $x$ from its own extremal solution, so equal $x_0$ need not mean equal area radius.}
\label{fig:boundary}
\end{figure}

Suppose first that the energy changes only through the ingoing flux, $\dot m=J$. Then the auxiliary variable $B\equiv m+w$ obeys $\dot B=w^2$. It never decreases; it equals $m$ before the flux and tends to the final value $m_f$ of $m$ afterwards. Thus $B(\tau)$ provides a lower bound on the final energy: any decrease in the energy is compensated by the subsequent evolution. Define the boundary function $P_0$ and the gap $G_0$ by
\begin{equation}
P_0(x)=\tfrac12\big(x+\tfrac14\big)^2+\tfrac1{32},\qquad G_0=P_0(x)-B .
\end{equation}
Along a light ray,
\begin{equation}
\dot G_0=\big(x+\tfrac14\big)G_0-\Big(w-\frac x2-\frac18\Big)^2 .
\label{eq:gap0}
\end{equation}
The relevant boundary is $\hat P_0(x)=P_0(\max\{x,-\frac14\})$ [dashed curve in Fig.~\ref{fig:boundary}(a)]. For $x\ge-\frac14$, Eq.~\eqref{eq:gap0} preserves $G_0\le0$ whatever the flux, because $G_0$ times a positive integrating factor cannot increase. For $x<-\frac14$, $\hat P_0-B=\frac1{32}-B$ cannot increase either. A ray starting on or above the boundary therefore satisfies $\hat P_0(x)\le B\le m_f$ from then on. Since $\hat P_0(x)>x^2/2$ for $x>-\frac14$, the ray stays inside the final outer horizon $x_+=\sqrt{2m_f}$ and does not escape~(Appendix~\ref{s:theorem}). To prove escape below the boundary it suffices to exhibit one admissible flux. If the ray lies below the boundary at $x<-\frac14$, it first drifts to $-\frac14$ with $w=0$. From any $x\ge-\frac14$ with positive gap, the choice $w=x/2+1/8$ gives $\dot x=D_0+G_0$ and $\dot G_0=4D_0G_0$ with $D_0=x/4+1/16$. Once $x>0$, either $G_0>D_0$ already or $dG_0/dx\ge2G_0$ as long as $G_0\le D_0$, so $G_0$ eventually exceeds $D_0$, which grows only linearly. Once $x>0$ and $x^2/2>B$, the control is switched off smoothly. The subsequent compensation can be delayed until it can no longer recapture the ray~(Appendix~\ref{s:theorem}). Within this model the flash is real: light emitted arbitrarily close to the singular boundary reaches distant observers. This is a violation of weak cosmic censorship of the kind Ford and Roman asked about, for a prescribed interior. Step~2 shows that these rays no longer escape once the radiation of the black hole is included.

Before the flux, $w=0$ and $B=m\equiv\eta$. At leading order, light that starts just below the inner horizon $x_-=-\sqrt{2\eta}$ lies below the boundary if and only if $\eta<\frac1{32}$, which is Eq.~\eqref{eq:qeionly}. For light that starts on the extremal sphere $x=0$ the condition is weaker, $\eta<\frac1{16}$, that is, $S-S_{\rm ext}<\frac{c}{12\sqrt{2}}$.

In the Reissner--Nordstr\"om example, the rays that start just below the inner horizon are those emitted arbitrarily close to the singular boundary. In the full geometry at finite $k\equiv K/Q^2$, escape means arrival at $\scri$. Both thresholds are sharp: for every $\eta$ strictly below the corresponding threshold, there are explicit smooth states of the field that allow the light to escape. In such a state, a slow descent returns $\int_{-\infty}^{\tau}w(s)\,ds$ to zero after the escape, and a reflected, stretched copy of the pulse cancels the remaining coordinate shift, at the price of a larger final mass~(Appendix~\ref{s:states}). At finite $k$, the exact thresholds~(Appendix~\ref{s:thresholds}) have the small-$k$ expansions $\eta_{\rm in}=\frac1{32}-\frac{k}{32}+O(k^2)$ and $\eta_Q=\frac1{16}-\frac{3k}{32}+O(k^2)$, with escape occurring strictly below these thresholds.

\section{Step 2: including black-hole radiation}\label{sec:step2}
Step 1 ignores the fact that the black hole itself radiates in this field. In the throat this radiation can be included together with its backreaction~\cite{FabbriNN2000,AlmheiriPolchinski2015,EMV2016}. The metric~\eqref{eq:throat} has curvature $R=-2$, so the trace of the stress tensor is the constant $T^a{}_a=(c/24\pi)R=-K$. We write $T_{ab}=\hat T_{ab}-\frac12Kg_{ab}$. The trace part shifts the dilaton, which measures the area of the transverse sphere, by a constant; it leaves the metric unchanged. The remaining $vv$ equation is $C\mu'=\hat T_{vv}$, where $\hat T_{vv}$ is the chiral ingoing component. A local change of the time coordinate, $V=F(v)$, where $V$ is the Poincar\'e time, brings the metric~\eqref{eq:throat} to the Poincar\'e form, in which $\mu=0$, provided that $\mu=-\{F,v\}$. Hence $E=-C\{F,v\}$.

The state of the field enters in two places~(Appendix~\ref{j:eqs}). For the outgoing modes we choose the vacuum of the Poincar\'e time, as in the transmitted model of evaporation. This is a choice: regularity on the horizon alone does not single it out. The outgoing modes leave the throat without reflection. Their chiral stress component vanishes in the throat, so the geometry keeps the form~\eqref{eq:throat}, while a distant observer receives the flux $-(c/24\pi)\{F,v\}$. For a static black hole this is the thermal value $\pi cT^2/12$; for $E<0$ it is negative and has no thermal interpretation. The ingoing modes are prepared at infinity, where $j$ is defined by normal ordering with respect to $v$. The ingoing component $\hat T_{vv}$ differs from $j$ by the anomalous term in the conformal transformation law, which gives $\hat T_{vv}=j-\frac12K\mu=j+(c/24\pi)\{F,v\}$ for arbitrary $\mu(v)$~(Appendix~\ref{j:eqs}). The source is thus $j$ minus the flux that reaches infinity, as energy conservation requires. Therefore
\begin{equation}
\frac{dE}{dv}=j-\Gamma\,E,\qquad \Gamma=\frac{c}{24\pi C}=\frac{\pi c}{6W}.
\label{eq:relax}
\end{equation}
For $j=0$ this is the known exponential evaporation of a near-extremal black hole~\cite{FabbriNN2000,AlmheiriPolchinski2015,EMV2016}. It also holds for an arbitrary admissible ingoing state. In the variables~\eqref{eq:units} it becomes
\begin{equation}
\dot m=J-\gamma\,m,\qquad \gamma=\frac{C\,\Gamma}{K}=\frac12 .
\label{eq:mdot}
\end{equation}
The decay rate $\gamma$ contains no free parameter: $K$ and $C\Gamma$ are both fixed by the conformal anomaly, and $W$ cancels. The law~\eqref{eq:relax} is specific to this matter, state and boundary condition; it is not a general evaporation law.

With $B=m+w$ as before, Eqs.~\eqref{eq:ray}, \eqref{eq:riccati} and~\eqref{eq:mdot} give
\begin{equation}
\dot x=\frac{x^2}2-B+w,\qquad \dot B=w^2+\frac w2-\frac B2 .
\label{eq:system}
\end{equation}
The variable $B$ is no longer monotonic, because the radiation carries energy away. Instead we define the boundary function $P$ and the gap $G$,
\begin{equation}
P(x)=\frac{x^2}{2}+\frac x2,\qquad G=P(x)-B .
\end{equation}
A direct computation from Eq.~\eqref{eq:system} gives, for every $x$ and every $w$,
\begin{equation}
\dot G=x\,G-\Big(w-\frac x2\Big)^2 .
\label{eq:gap}
\end{equation}
For conformal vacua on the transmitted line, with a half-line entropy cut, we find that the gap is the rate of change of the generalized entropy of the sphere through which the ray passes, $G=(6/c)\dot S_{\rm gen}$, and, for positive gravitational entropy, has the sign of the quantum expansion~(Appendix~\ref{j:focus}). With this identification, Eq.~\eqref{eq:gap} is the established saturated focusing relation~\cite{Wall2012,AMM2019,FrankenRondeau2024,Franken2026}, expressed in terms of the time $\tau$ rather than an affine parameter along the ray. Our derivation of Eq.~\eqref{eq:gap} uses only the representation~\eqref{eq:riccati}: it holds for every smooth, compactly supported QEI-admissible flux, whether or not an entropy can be assigned to the corresponding state. Thus $G\,e^{-\int x\,d\tau}$ cannot increase. A ray with $G\le0$ keeps that sign and obeys $\dot x\le-x/2+w$. Smooth $w$ is bounded on every compact time interval, so $x$ cannot reach $+\infty$ in finite time.

Suppose now that the ingoing field is in its vacuum up to a time $\tau_0$, at which $m=\eta>0$. Then $w=0$ and $B=\eta$, and a ray at $x=0$ has $G=-\eta<0$. Because $m$ depends only on $\tau$, outgoing radial rays cannot cross, by uniqueness for their evolution equation. Hence every such ray at $x\le0$ at that time remains below the ray starting at $x=0$. Therefore
\begin{equation}
\text{no light from }x\le0\text{ at }\tau_0\text{ leaves the throat},
\label{eq:main}
\end{equation}
for any $\eta>0$ and any flux sent in afterwards that obeys the QEI. Both thresholds of Step~1 have disappeared: the energy may still be driven below extremality, but this light does not escape. Figure~\ref{fig:boundary}(b) shows this for one incident flux: the mass crosses extremality in both models, but only the ray of Step~1 leaves the throat~(Appendix~\ref{j:checks}). Here $x=0$ denotes the horizon of the semiclassical extremal solution. The dilaton shift displaces its area radius from the classical value by an amount of order unity in the dimensionless coordinate $x$ that depends on the renormalization condition~(Appendix~\ref{j:eqs}).

\section{Sharpness, later launches, and the critical rate}\label{sec:critical}
For $x\ge0$, the condition $G\le0$ is both necessary and sufficient for the exclusion of escape. Indeed, for $x\ge0$ and $G>0$, the control $w=x/2$ gives $\dot x=G$ and $\dot G=xG$, so the ray leaves the throat in a finite time. The control is then switched off at a large finite $x$, and the profile is completed to that of a transformed vacuum~(Appendix~\ref{j:thm}).

For $x<0$ a positive gap can be lost before the ray reaches $x=0$. With $s=-x$, escape is possible if and only if
\begin{equation}
G>g(s),\quad g=y^2,\quad \frac{dy}{ds}=\sqrt{y^2+s}-y,\quad y(0)=0 ,
\label{eq:left}
\end{equation}
which defines $g$ uniquely. Indeed, for the shifted control $\nu=w-x/2$ and the margin $\Phi=G-g(s)$ one finds $\dot\Phi=(g'-s)\Phi-(\nu-g'/2)^2$, and the choice $\nu=g'/2$ carries a positive $\Phi$ to $x=0$~(Appendix~\ref{j:thm}). Together with $G>0$ for $x\ge0$ this gives the complete escape boundary $B<P_*(x)$, with $P_*=P$ for $x\ge0$ and $P_*=P-g(-x)$ for $x<0$, the solid curve in Fig.~\ref{fig:boundary}(a).

A later flux changes the black hole and with it the region from which light can escape~(Appendix~\ref{j:thm}). Nevertheless, Eq.~\eqref{eq:system} implies, for every later history,
\begin{equation}
\dot B+\tfrac12\big(B+\tfrac18\big)=\big(w+\tfrac14\big)^2\ \ \Longrightarrow\ \ B(\tau)>-\tfrac18 .
\label{eq:Bbound}
\end{equation}
Explicitly, $B>B_{\inf}(T)\equiv-\frac18+(\eta+\frac18)e^{-T/2}$ at elapsed time $T=\tau-\tau_0>0$; this infimum is approached, not attained, by fast smooth ramps to a plateau $w=-\frac14$. We find that a new ray launched at $x$ at time $T$ can be released by some history if and only if $P_*(x)>B_{\inf}(T)$. At $x=0$ this means $T>2\ln(1+8\eta)$. The ray of Eq.~\eqref{eq:main} remains confined. As $T\to\infty$ the protected region shrinks to $x\le x_\dagger\simeq-0.337$, where $P_*(x_\dagger)=-\frac18$~(Appendix~\ref{j:thm}).

Finally, we show that the rate is exactly critical. Suppose that $\gamma$ in Eq.~\eqref{eq:mdot} is treated as a free nonnegative constant. With $P_\gamma=\frac12x^2+\gamma x$ and $G=P_\gamma-B$ the identity becomes
\begin{equation}
\dot G=x\,G-\Big(w-\frac x2\Big)^2-\frac12\Big(\gamma-\frac12\Big)x^2 .
\label{eq:gapgamma}
\end{equation}
At $\gamma=\frac12$ the additional $x^2$ term vanishes, and the evolution equation reduces exactly to the focusing identity~\eqref{eq:gap}. For $\gamma\ge\frac12$ the last term has the favorable sign, and statement~\eqref{eq:main} persists. For every constant rate $0\le\gamma<\frac12$ it fails for vacuum-prepared launches at $x=0$ with sufficiently small $\eta>0$. A short, weak pulse moves the ray to $x>0$ at the cost of a small negative gap, and, with $w=x/2$ afterwards, the positive source $\frac12(\frac12-\gamma)x^2$ drives the gap through zero, after which the ray exits~(Appendix~\ref{j:rate}). For $0<\gamma<\frac12$ the restriction to small $\eta$ can be dropped. If no flux is sent in for a while, $m=\eta e^{-\gamma\tau}$ decays and the ray approaches $x=0$ from the inside, so every vacuum-prepared black hole reaches the configuration from which the pulse works. Waiting does not help at $\gamma=0$, where the mass does not decay and the threshold $\eta<\frac1{16}$ of Step~1 stands. The rate $\gamma=\frac12$ is thus the smallest constant rate that excludes escape from the throat for all vacuum-prepared launches at $x\le0$. A long wait, however, takes the black hole to energies at which the mean-field description fails, so the statement for $0<\gamma<\frac12$ concerns the equations, not an observable flash.

\section{Conclusion}\label{sec:conclusions}
We have shown that a temporary drop of the mass below extremality does not by itself decide whether a distant observer can see the interior. In the charged Vaidya model we found the sharp condition for escape from arbitrarily small radii: the entropy above extremality must be below $c/24$ at leading order. With radiation in the JT model, we proved that no incident flux satisfying the QEI can release a ray launched at or inside $x=0$ at the vacuum-preparation time, provided that the initial excess energy is positive. Later histories can release newly launched rays, according to the escape condition derived above. We determined the complete escape boundary and showed that the dimensionless physical decay rate equals the critical one. For the specified conformal vacua and entropy cut, quantum focusing explains the exclusion; however, the critical rate does not follow from saturation of the strengthened quantum null energy condition alone.

The scaled Step~2 throat equations contain no free parameter, so the throat results extend to spherical JT throats within the leading-order approximation, provided that the same transmitted conformal field, transparent boundary conditions, Poincar\'e vacuum for outgoing modes, time normalization and incoming QEI are assumed. They are not a claim about every near-extremal geometry. An exit from the throat reaches a distant observer only if the exterior is specified: Step~1 does this with the charged Vaidya geometry, while in Step~2 the firm statement is the exclusion.

Our statements are exact for the mean-field equations of the leading-order throat theory. At the initial preparation time, the condition $c^2\eta\gg72$ places the excess energy well above the scale $2/W$ at which fluctuations of the throat become large~\cite{Preskill1991,IliesiuTuriaci2021}; at the deep-interior threshold of Step~1 this requires $c\gg48$. This scale separation cannot hold throughout a history that crosses $E=0$~\cite{Brown2024,Biggs2025}. The interior is prescribed, not formed from regular initial data~\cite{Gralla2025,GrallaErratum}, and the quantum fluxes at its inner horizon~\cite{ZilbermanOri2021} are not included. For general quantum fields in four dimensions, no corresponding general lower bound is available for the energy sampled along a null ray~\cite{FewsterRoman2003}. The effects of finite-throat corrections to the decay rate~(Appendix~\ref{j:rate}), realistic transmission and rotation~\cite{Moitra2019} remain open. The method used here, expressing the incident flux in terms of the control function $w$ and constructing a comparison function along the ray, can be applied to these questions. Whether an escaping ray carries a detectable signal is a separate question.

\section*{Acknowledgement}
\addcontentsline{toc}{section}{Acknowledgement}
The author is grateful to Fatimah Shojai and Hong Lü for useful discussions. This work is supported in part by the National Natural Science Foundation of China (NSFC)
Grant Nos. W2533015, 12375052, and 11935009 and by the Tianjin University Self-Innovation
Fund for Extreme Basic Research Grant No. 2025XJ21-0007. The author utilized AI tools for both research and language editing.

\clearpage
\begin{appendix}
\numberwithin{equation}{section}
\renewcommand{\theequation}{\thesection.\arabic{equation}}

\section{Step 1: the quantum energy inequality alone}\label{app:step1}

\subsection{Setup, conventions, and the quantum energy inequality}\label{s:setting}

This section proves the statements of Step~1, in which the quantum energy inequality is the only constraint on the incident flux. \secname~\ref{app:step2} then includes the radiation of the black hole. In this section $\epsilon=M_i-Q$ is the initial excess mass. We restore $\hbar$ and retain the full dependence on $k=K/Q^2$.

\paragraph*{Metric, patch and units.} We use $G=k_B=1$ and unit speed of light, and keep $\hbar$. Then $Q$, $M$, $r$ and $v$ are lengths, $\hbar$ and $K$ have dimensions of length squared, and $W$ (\secname~\ref{s:scales}) has dimensions of inverse length. The charged Vaidya metric is
\begin{equation}
ds^2=-f\,dv^2+2\,dv\,dr+r^2d\Omega^2,\qquad f=1-\frac{2M(v)}{r}+\frac{Q^2}{r^2},
\label{s:metric}
\end{equation}
with constant $Q>0$. After the Coulomb (Maxwell) stress is subtracted, the additional ingoing null component of the stress tensor obeys $4\pi r^2T_{vv}=M'(v)$. We work in the ingoing chart $(v,r)$ with $r>0$, attached to the original asymptotic end; $\scri$ denotes its future null infinity. Before the flux $M=M_i=Q+\epsilon$ with $0<\epsilon\ll Q$, and after it $M=M_f$. Outside the flux the metric is Reissner--Nordstr\"om (RN) in ingoing coordinates, with $r^2f=(r-r_-)(r-r_+)$, $r_\pm=M\pm(M^2-Q^2)^{1/2}$. The chart covers the exterior, the region $r_-<r<r_+$ and the region $0<r<r_-$. The set $r=0$ is a timelike singular boundary and is not part of the manifold. In this model the stationary past extends to $v\to-\infty$.

\paragraph*{Flux class.} The allowed fluxes are $M'\in C_c^\infty(\mathbb R)$ that obey
\begin{equation}
\int_{\mathbb R}\big[K\,g'(v)^2+M'(v)\,g(v)^2\big]\,dv\ \ge\ 0\qquad\text{for all real }g\in C_c^\infty(\mathbb R),
\label{s:qei}
\end{equation}
with a constant $K>0$.

\paragraph*{Chiral normalization.} With $T^{00}=T_R(t-x)+T_L(t+x)$, Theorem~4.1 of Ref.~\cite{FewsterHollands2005} gives Eq.~\eqref{s:qei} for a single chiral component of a unitary positive-energy conformal field theory with $M'=\langle T\rangle_\psi$ and $K=c\hbar/(12\pi)$~\cite{FewsterLectures,Flanagan1997,Fewster2004}.

We use this chiral mean flux as the integrated radial source throughout the Vaidya patch. This neglects scattering, outgoing radiation, trace terms and stress fluctuations. General four-dimensional fields need not obey a null QEI~\cite{FewsterRoman2003}.

\paragraph*{Dimensionless variables.} Only $K$ and $Q$ set scales. We define
\begin{equation}
k=\frac K{Q^2},\quad \tau=\frac{Kv}{Q^3},\quad x=\frac{r^2-Q^2}{2K},\quad R=\frac rQ=\sqrt{1+2kx},\quad m=\frac{Q^3(M-Q)}{K^2},\quad \eta=\frac{Q^3\epsilon}{K^2}.
\label{s:units}
\end{equation}
A dot denotes $d/d\tau$. Since $v=Q^3\tau/K$, $M'=(K^3/Q^6)\dot m$ and $g'=(K/Q^3)\dot g$,
\begin{equation}
\int\big[Kg'^2+M'g^2\big]\,dv=\frac{K^2}{Q^3}\int\big(\dot g^2+\dot m\,g^2\big)\,d\tau .
\label{s:qeiscaled}
\end{equation}
The inequality therefore contains no parameter.

\subsection{The Riccati lemma}\label{s:riccati}

\begin{lemma}\label{lem:riccati}
Let $\dot m\in C^\infty_c(\mathbb R)$. Then $q[g]\equiv\int(\dot g^2+\dot m g^2)\,d\tau\ge0$ for all real $g\in C_c^\infty(\mathbb R)$ if and only if $\dot m=w^2-\dot w$ for a smooth $w$ that vanishes before the support of $\dot m$. In that case $w=-\dot u/u$, where $\ddot u=\dot m u$ with $u=1$ before the flux, and $u>0$ everywhere.
\end{lemma}

\begin{proof}
($\Leftarrow$) $\dot g^2+(w^2-\dot w)g^2=(\dot g+wg)^2-(wg^2)^{\boldsymbol\cdot}$, and the last term integrates to zero.

($\Rightarrow$) Since $\dot m$ is bounded, $q$ extends by continuity to compactly supported $H^1$ functions and stays nonnegative, so $q[p,h]^2\le q[p]\,q[h]$ for the associated bilinear form. Let $\tau_s$ be the start of the flux, and suppose that $u$ has a first zero $\tau_0>\tau_s$. Then $\dot u(\tau_0)\ne0$, by uniqueness for the linear equation. For $L>0$ let $p_L=0$ for $\tau<\tau_s-L$, $p_L$ linear from $0$ to $1$ on $[\tau_s-L,\tau_s]$, $p_L=u$ on $[\tau_s,\tau_0]$, and $p_L=0$ for $\tau>\tau_0$. Integration by parts, with $\dot u(\tau_s)=0$ and $u(\tau_0)=0$, gives $q[p_L]=1/L$. For $h\in C_c^\infty$ supported in a small interval around $\tau_0$, it gives $q[p_L,h]=\dot u(\tau_0)h(\tau_0)$. Taking $h(\tau_0)=1$ and $L\to\infty$ contradicts $q[p_L,h]^2\le q[p_L]q[h]$. Hence $u>0$, and $w=-\dot u/u$ is smooth and satisfies $\dot w=w^2-\dot m$.
\end{proof}

\paragraph*{Consequences.} Let $B\equiv m+w$. Then $\dot B=w^2$, so
\begin{equation}
B(\tau)=\eta+\int_{-\infty}^\tau w^2\,d\tau',\qquad m=B-w .
\label{s:B}
\end{equation}
After the flux $\ddot u=0$, so $u$ is affine. Since $u>0$ for all later $\tau$, $\dot u\ge0$; hence $w\le0$ and $w\to0$ as $\tau\to\infty$. Therefore $B$ increases from $\eta$ to $m_f$, and
\begin{equation}
\eta\le B(\tau)\le m_f,\qquad M_f\ge M_i .
\label{s:Bbounds}
\end{equation}
A nontrivial pulse has $m_f>\eta$. Conversely every smooth compactly supported $w$ yields an admissible flux by the factorization above.

\subsection{Outgoing light and causal curves}\label{s:light}

\paragraph*{Exact ray equation.} Along outgoing radial null rays $dr/dv=f/2$. With $z=(r^2-Q^2)/2$,
\begin{equation}
\frac{dz}{dv}=\frac{rf}{2}=\frac{(r-Q)^2}{2r}-(M-Q).
\end{equation}
In the variables~\eqref{s:units} this becomes, exactly,
\begin{equation}
\dot x=H_k(x)-m(\tau),\qquad H_k(x)=\frac{(R-1)^2}{2k^2R}=\frac{2x^2}{R(1+R)^2}=\rho\,\frac{x^2}2,\qquad \rho=\frac4{R(1+R)^2}.
\label{s:ray}
\end{equation}
The function $H_k$ is defined for $x>-1/(2k)$ (i.e., $r>0$), with $H_k'(x)=x/R^3$. It vanishes only at $x=0$, decreases on $(-1/(2k),0)$, increases on $(0,\infty)$, diverges like $(2k^2R)^{-1}$ as $r\to0$, and grows like $(x/(2k^3))^{1/2}$ as $x\to\infty$. Expanding in $k$ at fixed $x$,
\begin{equation}
H_k(x)=\frac{x^2}2-kx^3+O(k^2),\qquad H_0(x)=\frac{x^2}2 .
\label{s:Hexp}
\end{equation}
The factor $\rho$ decreases with $R$, and $\rho=1$ at $r=Q$. Hence $H_k\le H_0$ for $x\ge0$ and $H_k\ge H_0$ for $x\le0$. At fixed $x>0$, $H_k$ decreases as $k$ grows; at fixed $x<0$, it increases.

\paragraph*{Causal curves.} For a future-directed causal curve with $dv>0$, $ds^2\le0$ gives $2\,dr/dv\le f-r^2(d\Omega/dv)^2\le f$, so $\dot x\le H_k(x)-m$. Segments with $dv=0$ are ingoing null and decrease $r$. The right side of Eq.~\eqref{s:ray} is locally Lipschitz in $x$ on $x>-1/(2k)$ and continuous in $\tau$. Therefore the comparison principle applies: if $\dot x_1\le H_k(x_1)-m$ and $\dot x_2=H_k(x_2)-m$ with $x_1(\tau_0)\le x_2(\tau_0)$, then $x_1\le x_2$ afterwards. No continuation through $r=0$ is used.

\paragraph*{Stationary regions.} If $m>0$ is constant, the horizons $x_-<0<x_+$ solve $H_k(x)=m$. For $x<x_-$ outgoing rays move outward, for $x_-<x<x_+$ inward, and for $x>x_+$ outward. The inner horizon thus attracts outgoing rays from both sides, and the outer horizon repels them. If $m<0$ there are no horizons; at $m=0$ there is a degenerate horizon at $x=0$. After the flux the geometry is RN with $m_f\ge\eta>0$. A causal curve that eventually stays in $x\le\bar x<x_{+,f}$ does not reach $\scri$. An outgoing radial null ray that is outside the final outer horizon after the flux reaches $\scri$.

\paragraph*{Emission events near $r=0$.} In the stationary past, outgoing rays obey $dr/dv=(r-r_-)(r-r_+)/2r^2$, which is positive for $0<r<r_-$. The advanced time needed to travel from $r_n$ to $r_a<r_-$,
\begin{equation}
\Delta v(r_n,r_a)=\int_{r_n}^{r_a}\frac{2r^2\,dr}{(r-r_-)(r-r_+)},
\label{s:travel}
\end{equation}
stays finite as $r_n\to0$, because the integrand vanishes at $r=0$. It diverges logarithmically as $r_a\to r_-$. Hence the stationary ray through a launch event $(v_a,r_a)$ with $r_a<r_-$, traced back, reaches every $0<r_n<r_a$ at a finite earlier advanced time. It passes through emission events with $r_n\downarrow0$, where the curvature diverges. Conversely, a stationary ray from $r<r_-$ never reaches $r_-$, so before the flux it stays below the inner horizon. By choosing the emission time one can place the ray at any $x_a<x_-$ when the flux begins.

\subsection{The escape boundary function}\label{s:boundary}

\begin{lemma}\label{lem:P}
For $k>0$ and $x>-1/(2k)$ let
\begin{equation}
P_k(x)=\int_0^\infty e^{-t}\,H_k\big(x+\tfrac t4\big)\,dt,\qquad D_k=P_k-H_k .
\label{s:Pk}
\end{equation}
Then:
(i) $P_k$ is finite and smooth on $(-1/(2k),\infty)$, and finite at $x=-1/(2k)$, where $H_k$ diverges.
(ii) $P_k'=4D_k$.
(iii) $D_k>0$ on $[0,\infty)$.
(iv) $(e^{-4x}D_k)'=-e^{-4x}H_k'>0$ on $(-1/(2k),0)$, and $D_k\to-\infty$ at the left endpoint.
(v) $D_k$ has exactly one zero $x_*\in(-1/(2k),0)$. $P_k$ decreases on $(-1/(2k),x_*)$ and increases on $(x_*,\infty)$, and $P_k(x_*)=H_k(x_*)$.
(vi) $H_k>P_k$ for $x<x_*$, $H_k<P_k$ for $x>x_*$, and $P_k\to\infty$ as $x\to\infty$.
(vii) $D_k$ is bounded on $[x_*,\infty)$, and $D_k\to0$ as $x\to\infty$.
For $k=0$ the same definition gives $P_0=\frac12x^2+\frac14x+\frac1{16}=\frac12(x+\frac14)^2+\frac1{32}$, $D_0=\frac14x+\frac1{16}$ and $x_*=-\frac14$.
\end{lemma}

\begin{proof}
(i) $H_k$ grows like $x^{1/2}$, and near $r=0$ it diverges like $t^{-1/2}$ in the integration variable, which is integrable. (ii) $P_k'=\int_0^\infty e^{-t}H_k'(x+t/4)\,dt=4\int_0^\infty e^{-t}\frac{d}{dt}H_k(x+t/4)\,dt=-4H_k(x)+4P_k(x)$, by integration by parts. (iii) For $x\ge0$, $H_k(x+t/4)>H_k(x)$ for $t>0$, because $H_k$ increases on $[0,\infty)$. (iv) Using (ii), $(e^{-4x}D_k)'=e^{-4x}(P_k'-H_k'-4D_k)=-e^{-4x}H_k'$, which is positive where $H_k$ decreases. At the left endpoint $P_k$ is finite and $H_k\to\infty$. (v) By (iv), $e^{-4x}D_k$ increases strictly from $-\infty$ to $D_k(0)>0$ on $(-1/(2k),0]$, so it has one zero there; by (iii) there is none on $[0,\infty)$. The monotonicity of $P_k$ follows from (ii). (vi) The signs of $D_k$ follow from (iv) and (v), and $P_k>H_k\to\infty$ for $x>0$. (vii) For $x\ge0$, $0<D_k(x)\le\frac14\int_0^\infty te^{-t}\sup_{y\ge x}H_k'(y)\,dt$, and $H_k'(y)\to0$ as $y\to\infty$. The case $k=0$ is an elementary integral.
\end{proof}

\paragraph*{First-order expansion.} Inserting Eq.~\eqref{s:Hexp} into Eq.~\eqref{s:Pk},
\begin{equation}
P_k(x)=P_0(x)-k\Big(x^3+\frac34x^2+\frac38x+\frac3{32}\Big)+O(k^2).
\label{s:Pexp}
\end{equation}
At $x=0$ this gives $P_k(0)=\frac1{16}-\frac{3k}{32}+O(k^2)$. Since $D_0'(-\frac14)=\frac14$ and $D_k=D_0+O(k)$ uniformly near $-\frac14$, the unique zero satisfies $x_*=-\frac14+O(k)$. As $P_0'(-\frac14)=0$, this shift does not contribute at first order, and $P_k(x_*)=\frac1{32}-\frac{k}{32}+O(k^2)$. To justify integration of the expansion, write $H_k(y)=y^2f(ky)$ with $f(z)=2/[\sqrt{1+2z}\,(1+\sqrt{1+2z})^2]$. For fixed bounded $x$ and sufficiently small $k$, $f''$ is bounded on $[kx,\infty)$. The remainder is bounded by a constant times $k^2(x+t/4)^4$, integrable against $e^{-t}dt$.

\paragraph*{Escape boundary.} We write $\hat P_k(x)\equiv P_k(\max\{x,x_*\})=\min_{y\ge x}P_k(y)$. It is continuous and nondecreasing.

\subsection{The escape-boundary theorem}\label{s:theorem}

\begin{theorem}\label{thm:main}
Fix $k>0$. Consider an event on an outgoing radial light ray at position $x$, at an advanced time when the auxiliary variable equals $B$. The prior flux is the restriction of an allowed history. In both parts we vary its smooth continuation within the class of \secname~\ref{s:setting}, keeping that past fixed. This is a condition on the mean flux.
\begin{itemize}
\item[(a)] If $B\ge\hat P_k(x)$, no future-directed causal curve from that event reaches $\scri$, whatever the later flux.
\item[(b)] If $B<\hat P_k(x)$, there is an allowed continuation of the flux for which the ray reaches $\scri$.
\end{itemize}
\end{theorem}

\begin{lemma}[Squared gap]\label{lem:gap}
Let $G=P_k(x)-B$ along a future-directed causal curve, parametrized by $\tau$ where $dv>0$. Wherever $x\ge x_*$,
\begin{equation}
\dot G\le4D_kG-(w-2D_k)^2,
\label{s:gap}
\end{equation}
with equality for outgoing radial null rays.
\end{lemma}

\begin{proof}
By Lemma~\ref{lem:P}(ii) and Eq.~\eqref{s:B}, $\dot G=4D_k\dot x-w^2$. Where $D_k\ge0$, the causal bound $\dot x\le H_k-B+w$ gives $\dot G\le4D_k(H_k-B+w)-w^2$. With $H_k=P_k-D_k$ this equals $4D_kG-4D_k^2+4D_kw-w^2=4D_kG-(w-2D_k)^2$.
\end{proof}

\begin{proof}[Proof of Theorem~\ref{thm:main}(a)]
Let $\hat G=\hat P_k(x)-B$ and $\hat D(x)=\max\{D_k(x),0\}$. The continued boundary is $C^1$ with $\hat P_k'=4\hat D$, including at $x_*$. Parametrize a locally absolutely continuous future-directed causal curve by $\lambda$. Where $d\tau/d\lambda>0$, Lemma~\ref{lem:gap} applies on the right of $x_*$, and on the left $d\hat G/d\lambda=-w^2\,d\tau/d\lambda$. Where $d\tau/d\lambda=0$ one has $dx/d\lambda\le0$. Thus, almost everywhere,
\[
\frac{d\hat G}{d\lambda}\le\Big[4\hat D(x)\,\hat G-\big(w-2\hat D(x)\big)^2\Big]\frac{d\tau}{d\lambda} .
\]
Multiplication by $\exp[-4\int\hat D(x)\,d\tau]$ along the curve shows that $\hat G\le0$ persists whenever it holds initially, including the case of equality and repeated crossings of $x_*$. Hence $\hat P_k(x)\le B\le m_f$ by Eq.~\eqref{s:Bbounds}. Let $\bar x=\max\{y:\hat P_k(y)\le m_f\}$, which is finite because $\hat P_k$ is continuous, nondecreasing and unbounded. If $\bar x>x_*$, then $H_k(\bar x)<P_k(\bar x)=m_f$ by Lemma~\ref{lem:P}(vi), so $\bar x<x_{+,f}$. If $\bar x=x_*<0$, then also $\bar x<x_{+,f}$. The curve stays in $x\le\bar x$ and does not reach $\scri$.
\end{proof}

\begin{proof}[Proof of Theorem~\ref{thm:main}(b)]
We first construct an idealized continuation with jumps in $w$, and then smooth and complete it. At ideal jumps $x$ and $B$ are continuous, while $m=B-w$ may jump. Only the smoothed profiles are used as admissible fluxes.

\emph{Step 1: drift to $x_*$.} If $x<x_*$, set $w=0$. Then $m=B$ stays constant. Since $H_k$ decreases on $(-1/(2k),0)$, $\dot x=H_k(x)-B\ge H_k(x_*)-B=P_k(x_*)-B>0$ for $x\le x_*$. The ray reaches $x_*$ in finite time, with $G=P_k(x_*)-B>0$.

\emph{Step 2: feedback.} From $x_0\ge x_*$ with $G_0>0$, set $w=2D_k(x)$. Then $\dot x=D_k+G$ and $\dot G=4D_kG\ge0$, so $G\ge G_0$ and $\dot x\ge G_0$. First reach $x_b=\max(x_0,1)$ and denote the gap there by $G_b>0$. No obstruction can arise at finite $x$: $D_k$ is bounded along this trajectory, and $\dot G=4D_kG$ bounds $G$ on each finite time interval. The exit condition $H_k(x)>B$ is equivalent to $G>D_k$. If $G_b>D_k(x_b)$ we can already stop. Otherwise, while $G\le D_k$ we have $dG/dx=4D_kG/(D_k+G)\ge2G$. Thus $G\ge G_be^{2(x-x_b)}$ on this interval. Since $D_k$ is bounded for $k>0$ (Lemma~\ref{lem:P}(vii)) and $x$ increases at least linearly, the interval must end. Choose a finite time $\tau_1$ strictly inside the region $x>0$, $H_k(x)>B$, which is open, so that the strict inequalities hold on a neighborhood of the trajectory there, and set $\mu=H_k(x(\tau_1))-B(\tau_1)>0$. The condition $x>0$ is needed, because $H_k>B$ also holds for $x<x_-$.

\emph{Step 3: exit.} For $\tau>\tau_1$ set $w=0$. Then $m=B(\tau_1)$, and $\dot x=H_k(x)-B(\tau_1)\ge\mu$ increases with $x$. The ray runs to $r\to\infty$ outside the outer horizon of a stationary geometry.

\emph{Step 4: smoothing.} Fix a small $\delta>0$ and write $t_s=\tau_1+\delta$. Retain the prescribed past and interpolate smoothly from a smooth extension of it to the first ideal branch over a shrinking interval after $\tau_0$, the time of the event. Smooth each remaining join with a cutoff over an interval whose length tends to zero. Choose $w_n$ identically zero from $\tau_1+\delta/2$ until any later completion. The controls are uniformly bounded on $[\tau_0,t_s]$ and converge in $L^1\cap L^2$. Thus
\[
\|B_n-B\|_\infty\le\big(\|w_n\|_2+\|w\|_2\big)\|w_n-w\|_2 .
\]
Choose a compact interval inside $x>-1/(2k)$ that contains the reference trajectory in its interior. With $L_H$ a Lipschitz constant for $H_k$ there, Gronwall's inequality gives, up to the first exit from that interval,
\[
\|x_n-x\|_\infty\le e^{L_H(t_s-\tau_0)}\Big[(t_s-\tau_0)\|B_n-B\|_\infty+\|w_n-w\|_1\Big] .
\]
For large $n$ this precludes an exit before $t_s$ and gives $x_n(t_s)>0$ and $H_k(x_n(t_s))-B_n(t_s)>\mu/2$. Since $w_n(t_s)=0$, the ray is moving outward.

\emph{Step 5: completion.} For an arbitrary admissible past keep $w=0$ after the smoothed switch-off. This already gives a QEI-admissible continuation by the factorization of Lemma~\ref{lem:riccati} and escape by Step~3. For a vacuum launch we additionally realize a transformed vacuum. Choose the smoothed control nonnegative through the switch-off, using a nonzero feedback interval even if the ray is already outside. Let $I$ be the cost $\int w^2$ of the smoothed first segment, including a descent of duration $T\ge1$ (\secname~\ref{s:states}), and $\bar S$ its supremum of $|w|$; both are bounded uniformly in $T\ge1$. With the reflected copy of \secname~\ref{s:states}, every later mass obeys $m=B-w\le B(\tau_0)+2I+\bar S\equiv\bar m$, uniformly in the stretch factor $b\ge1$. Keep $w=0$ until $H_k(x)>\bar m+1$; this happens in a finite time, since $\dot x>0$ and $H_k\to\infty$. Waiting lengthens the plateau of $L$ and changes $b$, but not the bound $\bar m$. As long as $x$ remains above this position, $\dot x\ge H_k(x)-\bar m\ge1$ by the monotonicity of $H_k$ on $x>0$, which prevents a return. Since $H_k=O(\sqrt x)$ at large $x$ and the completed mass is bounded, a finite-time blow-up is impossible for $k>0$. After the last pulse the ray lies outside the final outer horizon in the original asymptotic end and reaches $\scri$.
\end{proof}

\paragraph*{The near-throat limit.} For $k=0$, $H_0=x^2/2$, $D_0=x/4+1/16$ and $x_*=-\frac14$. In Step~2 the exponential lower bound while $G\le D_0$ still forces entry into $G>D_0$ at positive $x$. After the smoothed switch-off $B_s<x_s^2/2$, so with $w=0$ and $x\ge x_s>0$ one has $\dot x\ge(\frac12-B_s/x_s^2)\,x^2$. This gives an exit from the throat in a finite time. The state is completed after the exit as in \secname~\ref{j:thm}. Arrival at $\scri$ is a separate conclusion of the construction at finite $k$.

\subsection{The two thresholds}\label{s:thresholds}

\begin{corollary}[Sphere $r=Q$]\label{cor:sphere}
A ray at $r=Q$ before the flux can be carried to $\scri$ if and only if $\eta<\eta_Q\equiv P_k(0)$. If $\eta\ge\eta_Q$, no causal curve from any event with $r\le Q$, at any advanced time, reaches $\scri$.
\end{corollary}
\begin{proof}
At $x=0>x_*$, $\hat P_k(0)=P_k(0)$. For $x\le0$, $\hat P_k(x)\le P_k(0)\le\eta\le B$ at all times. Apply Theorem~\ref{thm:main}.
\end{proof}

\begin{corollary}[Deep interior]\label{cor:inner}
Let $\eta_{\rm in}\equiv P_k(x_*)=H_k(x_*)$.
\begin{itemize}
\item[(a)] If $\eta<\eta_{\rm in}$, then $x_->x_*$. For each launch event with $x_a\in(x_*,x_-)$ at the onset of the flux there is a smooth field state (\secname~\ref{s:states}) for which the outgoing ray through it reaches $\scri$. By comparison, the same state carries every ray that is above $x_a$ at the onset. The ray through the launch event passes, in the stationary past, through emission events with $r_n\downarrow0$.
\item[(b)] If $\eta\ge\eta_{\rm in}$, then $x_-\le x_*$. No causal curve from any event with $r\le r_*\equiv(Q^2+2Kx_*)^{1/2}$, at any advanced time, reaches $\scri$. This region contains the original inner horizon and everything inside it.
\end{itemize}
\end{corollary}
\begin{proof}
Since $H_k$ decreases on $x<0$ and $H_k(x_-)=\eta$, $x_->x_*$ if and only if $\eta<H_k(x_*)$. (a) For $x_a\in(x_*,x_-)$, $\hat P_k(x_a)=P_k(x_a)>H_k(x_a)>\eta$, by Lemma~\ref{lem:P}(vi) and $x_a<x_-$. Theorem~\ref{thm:main}(b) and \secname~\ref{s:states} give the state. The emission events follow from Eq.~\eqref{s:travel}. (b) For $x\le x_*$, $\hat P_k(x)=P_k(x_*)\le\eta\le B$ at all times.
\end{proof}

\paragraph*{Meaning of visibility.} For the escaping ray of Corollary~\ref{cor:inner}(a), the stationary radial null equation in an affine parameter $\lambda$ gives $dr/d\lambda=\mathcal E>0$ in $0<r<r_-$, with $\mathcal E$ the conserved Killing energy. Thus the past endpoint at $r=0$ is at a finite affine distance, and the curvature diverges there. For the same pulse, a ray emitted earlier at the same small positive radius lies farther out at the onset of the pulse, still below $r_-$, and escapes by comparison. The finite time during which the mass is below extremality therefore does not imply a finite interval of visible emission times. The singular boundary is part of the prescribed causal setup; it is not produced by the pulse from regular data.

At finite $k$ both thresholds are exact for the prescribed geometry. Escape is achievable strictly below each, and exclusion includes equality. Since $H_k\le H_0$ for $x\ge0$, $\eta_Q\le\frac1{16}$ for every $k$.

\subsection{Quantum field states and flux compensation}\label{s:states}

\paragraph*{Transformed vacua.} A diffeomorphism $V$ of the line that is the identity outside a compact set extends smoothly to the circle and is unitarily implemented, $U(V)$, in the positive-energy representations considered in Refs.~\cite{FewsterHollands2005,FewsterLectures}. The stress tensor transforms as
\begin{equation}
U(V)\,T(v)\,U(V)^{-1}=V'(v)^2\,T(V(v))-\frac{c}{24\pi}\{V,v\},\qquad \{V,v\}=\frac{V'''}{V'}-\frac32\Big(\frac{V''}{V'}\Big)^2,
\end{equation}
in units $\hbar=1$. Hence $\psi_V=U(V)^{-1}\Omega$ has $\langle T(v)\rangle_{\psi_V}=-(K/2)\{V,v\}$. In the units~\eqref{s:units}, write $U(\tau)$ for $V$ and set $U'=e^L$. Then
\begin{equation}
w=\tfrac12L',\qquad \dot m=w^2-\dot w=-\tfrac12\{U,\tau\}.
\label{s:schwarzian}
\end{equation}

\begin{lemma}[Compensation]\label{lem:comp}
Let $w_1\in C_c^\infty$ with $\ell(\tau)=2\int_{-\infty}^\tau w_1\ge0$, $\ell\not\equiv0$, and $\ell=0$ outside a compact interval $I_1$. Set
\begin{equation}
b=\frac{\int(e^\ell-1)\,d\tau}{\int(1-e^{-\ell})\,d\tau}.
\label{s:b}
\end{equation}
Then $1\le b\le e^{\max\ell}$. Choose $\tau_2$ such that $\tau_2+bI_1$ lies to the right of $I_1$. Let $L(\tau)=\ell(\tau)-\ell((\tau-\tau_2)/b)$ and $U(\tau)=\tau+\int_{-\infty}^\tau(e^L-1)$. Then $U'=e^L>0$, $U$ is the identity outside a compact set, and $\psi_U$ has mean flux $\dot m=w^2-\dot w$ with
\begin{equation}
w=w_1(\tau)-\frac1b\,w_1\Big(\frac{\tau-\tau_2}b\Big),\qquad B(\tau)=\eta+I(\tau)+\frac1bI\Big(\frac{\tau-\tau_2}b\Big),\qquad I(s)=\int_{-\infty}^sw_1^2 .
\label{s:fullB}
\end{equation}
The copy adds $1/b$ times the cost and $1/b$ times the amplitude of the first segment, and $m_f=\eta+(1+1/b)I(\infty)$.
\end{lemma}
\begin{proof}
The two pieces of $L$ have disjoint supports. Their contributions to $\int(e^L-1)$ are $\int(e^\ell-1)$ and $-b\int(1-e^{-\ell})$, which cancel. Since $e^\ell-1=e^\ell(1-e^{-\ell})$, $b$ is the average of $e^\ell$ with nonnegative weight $1-e^{-\ell}$, which gives the bounds. Equation~\eqref{s:fullB} follows from Eqs.~\eqref{s:B} and~\eqref{s:schwarzian} and the disjoint supports.
\end{proof}

\paragraph*{Application.} For a launch before the flux, the history of Theorem~\ref{thm:main}(b) has $w\ge0$ up to the switch-off: $w=0$ during the drift, $w=2D_k\ge0$ during the feedback, and a smooth nonnegative cutoff. The function $\ell$ therefore rises to a plateau $\ell_s>0$. A descent $w=-(\ell_s/2)\beta((\tau-\tau_d)/T)/T$, with $\beta\ge0$ smooth and supported in $(0,1)$ and $\int\beta=1$, returns $\ell$ monotonically to zero. It costs $(\ell_s^2/4T)\int\beta^2$, and its amplitude is $O(\ell_s/T)$. Lemma~\ref{lem:comp} then applies, and the resulting $\psi_U$ is a smooth state whose mean flux realizes the escaping history. Escape survives because of Step~5 of the proof of Theorem~\ref{thm:main}.

\subsection{A complete example for Step 1}\label{s:example}

\paragraph*{Construction.} Let $S(t)=\psi(t)/[\psi(t)+\psi(1-t)]$ with $\psi(t)=e^{-1/t}$ for $t>0$ and $\psi=0$ otherwise. Take $\eta=0.03=0.96/32$ and the launch point $x_0=-\sqrt{2\eta}-10^{-3}\simeq-0.245949$. Let $x_{\rm ref}$ solve $\dot x=x^2/2-B+w$, $\dot B=w^2$, with $w=2D_0(x)=x/2+\frac18$, from $(x_0,\eta)$. The first segment is $w_1=w_{\rm main}+w_{\rm down}$, with
\begin{equation}
w_{\rm main}=\big(\tfrac12x_{\rm ref}+\tfrac18\big)\,S(\tau/\sigma)\,\big[1-S((\tau-\tau_c)/\sigma)\big],\qquad w_{\rm down}=-\frac{\ell_s}{2}\,\frac{S(s)S(1-s)}{n_bT_d},
\end{equation}
where $\sigma=0.1$ and $\tau_c=20.5$. The main pulse switches on for $0\le\tau\le0.1$ and off for $20.5\le\tau\le20.6$. The descent acts for $\tau_d=26.6\le\tau\le66.6$, with $s=(\tau-\tau_d)/T_d$, $T_d=40$, $n_b=\int_0^1S(s)S(1-s)\,ds$ and $\ell_s=2\int w_{\rm main}\simeq7.138$. The compensating copy of Lemma~\ref{lem:comp} starts at $\tau_2=71.6$. With it the profile returns to $w=0$, and the final mass is $m_f\simeq2.57$; the mass is negative over approximately $8.01\le\tau\le18.46$. Set $w_{\rm main}=0$ outside $[0,20.6]$, so the reference solution is only needed on that interval.

\subsection{Physical scales}\label{s:scales}

For the Reissner--Nordstr\"om black hole, $S=\pi r_+^2/\hbar$ and $T=\hbar(r_+^2-Q^2)/(4\pi r_+^3)$. The entropy slope at extremality is $W=dS/dT|_{r_+=Q}=4\pi^2Q^3/\hbar^2$, and $M-Q=WT^2/2+O(T^3)$. With $K=c\hbar/(12\pi)$, $K^2/Q^3=c^2/(36W)$. Hence, at leading order in $k$, $\epsilon_{\rm in}W=c^2/1152$ and $\epsilon_QW=c^2/576$, which correspond to $S-S_{\rm ext}=\frac{c}{24}$ and $S-S_{\rm ext}=\frac{c}{12\sqrt{2}}$, respectively. Since $S-S_{\rm ext}=WT$, the first condition is equivalent to $T<c/(24W)$, the third form of Eq.~(1) of the main text.

\section{Step 2: including black-hole radiation}\label{app:step2}

\subsection{Self-consistent equations in the throat}\label{j:eqs}

\secname~\ref{app:step1} treated the exact charged Vaidya geometry without outgoing radiation. Here the black hole also radiates. We use $G_{\rm N}=\hbar=1$ in this section. We first derive the throat equations~\cite{AlmheiriPolchinski2015,MSY2016,EMV2016,FabbriNN2000}, then impose the incident flux inequality.

\paragraph{Throat geometry.} Near extremality the region $|r-Q|\ll Q$ of the charged black hole is described by JT gravity. With only an ingoing traceless stress component, the exact solution is AdS$_2$--Vaidya,
\begin{equation}
ds^2=-(\rho^2-2\mu(v))\,dv^2+2\,dv\,d\rho,\qquad \phi=\phi_r\,\rho ,
\label{j:vaidya}
\end{equation}
which has $R=-2$ for every $\mu(v)$. The dilaton obeys $\nabla_a\nabla_b\phi-g_{ab}\Box\phi+g_{ab}\phi=-8\pi T_{ab}$. Since the trace anomaly gives $T^a{}_a=(c/24\pi)R=-K$, we split
\begin{equation}
T_{ab}=\hat T_{ab}-\tfrac12K\,g_{ab},
\label{j:That}
\end{equation}
where $\hat T_{ab}$ is traceless and, in the state specified below, has the single component $\hat T_{vv}$ in the coordinates of Eq.~\eqref{j:vaidya}. The trace part is solved by a constant shift of the dilaton, $\phi=\phi_r\rho+4\pi K$, and the $vv$ component then gives
\begin{equation}
C\,\mu'(v)=\hat T_{vv},\qquad C=\frac{\phi_r}{8\pi}.
\label{j:muprime}
\end{equation}
The source in Eq.~\eqref{j:muprime} is thus the trace-subtracted chiral component, not the full $vv$ component of $T_{ab}$ in these coordinates, which also contains $-\frac12Kg_{vv}$. The energy above extremality is $E=C\mu$. For the charged black hole $E=2\pi^2Q^3T^2$, so $C=Q^3$. Outgoing light obeys $d\rho/dv=\rho^2/2-\mu$. With $K=c/(12\pi)$ and the physical incident flux $j(v)$, the scaled variables are
\begin{equation}
\tau=\frac{Kv}{C},\quad x=\frac{C\rho}{K},\quad m=\frac{CE}{K^2},\quad J=\frac{C^2j}{K^3},\qquad \dot x=\frac{x^2}{2}-m .
\label{j:ray}
\end{equation}
In terms of the entropy slope $W=(\partial S/\partial T)_{T=0}$ one has $E=\frac12WT^2$ and $C=W/(4\pi^2)$, so that $EW=c^2m/36$. Nothing else about the black hole enters the scaled equations.

\paragraph{Poincar\'e coordinates.} The local map $V=F(v)$, $\rho_P=(\rho-F''/F')/F'$ brings Eq.~\eqref{j:vaidya} to the Poincar\'e form $-\rho_P^2dV^2+2\,dV\,d\rho_P$, provided
\begin{equation}
\mu(v)=-\{F,v\},\qquad \{F,v\}=\frac{F'''}{F'}-\frac32\Big(\frac{F''}{F'}\Big)^2 .
\end{equation}
Hence $E=-C\{F,v\}$, the Schwarzian energy. For a static black hole $F=\tanh(\pi Tv)/(\pi T)$ and $E=2\pi^2CT^2$.

\paragraph{The field.} A conformal field with central charge $c$ propagates freely through the throat. In conformal gauge $ds^2=-e^{2\omega}du\,dv$ the trace part $-\frac12Kg_{ab}$ has only a $uv$ component, so the $vv$ and $uu$ components of $T_{ab}$ and $\hat T_{ab}$ coincide there. They are
\begin{equation}
\hat T_{vv}=\,:\!T_{vv}\!:-\frac{c}{12\pi}\big[(\partial_v\omega)^2-\partial_v^2\omega\big],
\end{equation}
and similarly for $\hat T_{uu}$. In Poincar\'e coordinates the bracket vanishes. In double-null coordinates $(u,v)$ with $v$ fixed by asymptotic time, write $f=\rho^2-2\mu(v)$. Along a fixed outgoing null coordinate $u$ one has $\partial_v\rho|_u=f/2$, so $e^{2\omega}=-2\,\partial_u\rho$ and $\partial_v\omega=\frac14\partial_\rho f=\rho/2$. Consequently
\begin{equation}
\partial_v^2\omega=\frac{\rho^2-2\mu(v)}{4},\qquad(\partial_v\omega)^2-\partial_v^2\omega=\frac{\mu(v)}{2} .
\end{equation}
This calculation holds for an arbitrary time-dependent $\mu(v)$. With $\mu=-\{F,v\}$ the bracket equals $-\frac12\{F,v\}$. Hence
\begin{equation}
\hat T_{vv}=j(v)+\frac{c}{24\pi}\{F,v\},\qquad j\equiv\,:\!T_{vv}\!:_v .
\label{j:Tvv}
\end{equation}
Here $j$ is the flux sent in from the asymptotically flat region, normal-ordered with respect to the asymptotic time $v$.

\paragraph{Assumptions.}
\begin{enumerate}
\item \emph{Outgoing state and transmission.} Choose the Poincar\'e vacuum for outgoing modes and impose transparent boundary conditions~\cite{AlmheiriPolchinski2015,EMV2016}. Regularity alone would not fix this choice. The outgoing chiral stress vanishes in the throat. Identifying boundary and asymptotic times gives outgoing flux $-(c/24\pi)\{F,v\}=\Gamma E$. For a static black hole this is $\pi cT^2/12$. Its continuation to $E<0$ is state dependent and has no thermal interpretation.
\item \emph{The incident flux obeys the flat-space QEI in $v$}: $\int(Kg'^2+j\,g^2)\,dv\ge0$ for all real $g\in C_c^\infty(\mathbb R)$, with $K=c/(12\pi)$~\cite{FewsterHollands2005}. In scaled variables this is $\int(\dot g^2+J\,g^2)\,d\tau\ge0$.
\item \emph{Leading-order throat approximation}, controlled by $K/Q^2$ in the Reissner--Nordstr\"om example. Corrections, and the corresponding scales of validity, depend on the underlying black-hole geometry and are not included.
\end{enumerate}

\paragraph{The meaning of $x=0$.} Since $\phi_r=8\pi C$, the constant shift of the dilaton corresponds to a displacement $K/2C$ in $\rho$, that is, $\frac12$ in $x$: it is of order one in the scaled variable, although it is of relative order $K/Q^2$ in the radius. A local counterterm proportional to the volume changes the trace by a constant and hence changes this shift, so its value depends on the renormalization condition that defines the extremal radius. For this reason $x$ is defined in the radiating model as the coordinate $C\rho/K$ of the throat metric: $x=0$ is the horizon of the extremal solution, whose area radius $r_0$ differs from the classical value $Q$ by an amount of order $K/Q$. All statements of the radiating model are statements about this coordinate.

\paragraph{The self-consistent equation.} Inserting Eq.~\eqref{j:Tvv} into Eq.~\eqref{j:muprime} with $\{F,v\}=-E/C$,
\begin{equation}
\frac{dE}{dv}=j(v)-\Gamma E,\qquad \Gamma=\frac{c}{24\pi C}=\frac{\pi c}{6W} .
\end{equation}
In a perfectly transmitting exterior the second term represents energy radiated to infinity. In the scaled variables~\eqref{j:ray} the rate is $\gamma=C\Gamma/K=\frac12$, with no free parameter:
\begin{equation}
\boxed{\ \dot x=\frac{x^2}{2}-m,\qquad \dot m=J-\frac m2,\qquad J=w^2-\dot w\ }
\label{j:system}
\end{equation}
Here $J$ denotes incident flux. Section~\ref{s:riccati} proves the last equality for any smooth compactly supported flux obeying the QEI, with $w$ vanishing before the pulse. For a transformed vacuum $J=-\{U,\tau\}/2$ (\secname~\ref{s:states}).

\subsection{The gap identity}\label{j:gap}

Let $B=m+w$. Then
\begin{equation}
\dot x=\frac{x^2}2-B+w,\qquad \dot B=w^2+\frac w2-\frac B2 .
\label{j:xB}
\end{equation}
Define
\begin{equation}
P(x)=\frac{x^2}{2}+\frac x2,\qquad G=P(x)-B .
\end{equation}
\begin{lemma}[Gap identity]\label{lem:jgap}
Along every outgoing radial light ray, for every $w$,
\begin{equation}
\dot G=x\,G-\Big(w-\frac x2\Big)^2 .
\label{j:gapeq}
\end{equation}
\end{lemma}
\begin{proof}
$\dot G=(x+\frac12)(\frac{x^2}2-B+w)-w^2-\frac w2+\frac B2$. Substituting $B=\frac{x^2}2+\frac x2-G$ gives $(x+\frac12)(G-\frac x2+w)-w^2-\frac w2+\frac{x^2}{4}+\frac x4-\frac G2=xG-\frac{x^2}4+xw-w^2$.
\end{proof}

\begin{corollary}[Invariant set]\label{cor:jabs}
$G\,e^{-\int x\,d\tau}$ never increases. Hence if $G\le0$ at some time, then $G\le0$ at all later times, whatever the flux.
\end{corollary}

\begin{lemma}[Lower bound on $B$]\label{lem:jB}
Equation~\eqref{j:xB} implies $\dot B+\frac12(B+\frac18)=(w+\frac14)^2\ge0$. Hence, if $B=\eta>0$ at $\tau_0$, then $B(\tau)+\frac18\ge(\eta+\frac18)e^{-(\tau-\tau_0)/2}>0$ for all $\tau\ge\tau_0$.
\end{lemma}

\subsection{Escape from the throat}\label{j:thm}

Escape means $x\to+\infty$ in finite $\tau$. Outgoing radial null rays bound all other future causal curves from the same event. Uniqueness of solutions of $\dot x=x^2/2-m(\tau)$ preserves their order.

\begin{corollary}[Vacuum-prepared black hole]\label{cor:jvac}
Suppose the ingoing field is in its vacuum up to a time $\tau_0$, at which $m=\eta>0$. Then no ray at $x\le0$ at $\tau_0$ escapes, for any later flux that obeys the QEI.
\end{corollary}
\begin{proof}
At $\tau_0$, $w=0$ and $B=\eta$, so the ray at $x=0$ has $G=-\eta<0$. By Corollary~\ref{cor:jabs}, $G\le0$ at all later times along it, so $B\ge P(x)$ and $\dot x\le-\frac x2+w$. On any finite interval $x\le|x(\tau_0)|+\int|w|\,d\tau$, so $x$ cannot diverge. Rays at $x<0$ at $\tau_0$ stay below this ray.
\end{proof}

\paragraph{The complete boundary.} Let $g(s)$, $s\ge0$, be the solution of
\begin{equation}
\frac{dg}{ds}=2\sqrt{g^2+s\,g}-2g,\qquad g(s)=\tfrac49s^3+\dots\ \ (s\to0).
\label{j:g}
\end{equation}
The right side is not Lipschitz in $g$ at $g=0$, so the solution with $g(0)=0$ is not unique, and the branch must be specified. Write $g=y^2$ on a positive branch. The equation reduces to
\begin{equation}
y'=\sqrt{y^2+s}-y,\qquad y(0)=0 .
\label{j:y}
\end{equation}
The right side is continuous in $s$ and globally Lipschitz in $y$ for $s\ge0$, so this initial-value problem has a unique solution. It is positive for $s>0$, because $y'=\sqrt s>0$ at $y=0$. For small $s$, $0\le y'\le\sqrt s$ gives $y=O(s^{3/2})$, and then $y'=\sqrt s+O(s^{3/2})$, so
\begin{equation}
y=\tfrac23s^{3/2}+O(s^{5/2}),\qquad g=\tfrac49s^3+O(s^4).
\end{equation}
Any nonnegative solution of Eq.~\eqref{j:g} either remains zero or leaves zero at some $s_1\ge0$. On its positive interval its square root obeys Eq.~\eqref{j:y} with $y(s_1)=0$, and by uniqueness and scalar comparison it is bounded above by the branch that starts at $s_1=0$. The latter is therefore the largest nonnegative solution, and it is the one meant in Eq.~\eqref{j:g}.

\begin{theorem}\label{thm:jt}
Consider a ray at position $x$ at an instant when the gap is $G$, after a smooth incident history with vacuum past. Escape here means that some smooth QEI-admissible continuation of this mean flux releases the ray.
\begin{itemize}
\item[(a)] If $x\ge0$: escape is possible if and only if $G>0$.
\item[(b)] If $x<0$: escape is possible if and only if $G>g(-x)$.
\end{itemize}
\end{theorem}

\begin{proof}
\emph{(a), exclusion.} As in the proof of Corollary~\ref{cor:jvac}.

\emph{(a), escape.} Take $w=x/2$. Then $\dot x=G$ and $\dot G=xG$, so $G=G_0+(x^2-x_0^2)/2$ and $\dot x\ge G_0>0$: $x$ diverges in a finite time, and $G$ grows quadratically in $x$.

\emph{(b), exclusion.} Write $w=x/2+\nu$ and $s=-x>0$. Then $\dot x=G+\nu$ and $\dot G=-sG-\nu^2$. For $\Phi=G-g(s)$,
\[
\dot\Phi=(g'-s)\Phi-\big(\nu-g'/2\big)^2+(g'-s)g+g'^2/4\ \le\ (g'-s)\Phi ,
\]
because the last two terms cancel by Eq.~\eqref{j:g}. Hence $\Phi\le0$ persists while $x<0$, and the ray can reach $x=0$ only with $G\le g(0)=0$. Part (a) then applies. The argument holds for every solution $g$ with $g(0)=0$; the largest one gives the strongest statement.

\emph{(b), escape.} Take $\nu=g'(s)/2$. Then $\dot\Phi=(g'-s)\Phi$, so $\Phi>0$ persists, and $\dot x=\Phi+g+g'/2>0$. It remains to show that the ray arrives at $x=0$ with $G=\Phi>0$. Since $(g'-s)g+\frac14g'^2=0$, one has $s-g'=g'^2/4g>0$. Along the ray, therefore, $d\ln\Phi/ds=(s-g')/(\Phi+g+\frac12g')\le(s-g')/(g+\frac12g')$, and for the solution~\eqref{j:g} the last expression is $\frac{3}{2s}+O(1)$ for small $s$. Hence $\Phi\ge a\,s^{3/2}$ for some $a>0$ as $s\to0$. On the other hand $d\Phi/ds\le s$, so $\Phi(0)\ge a\,s^{3/2}-\frac12s^2>0$ for small $s$. Since $\Phi$ decreases along the ray, $\dot x\ge\Phi\ge\Phi(0)>0$ on the way, and the ray reaches $x=0$ in a finite time. Part (a) then applies. (For a solution that vanishes on an interval $[0,s_1]$ this step fails, which is why the largest solution is the boundary.)
\end{proof}

\paragraph{Completion to a physical state.} The feedback controls specify ideal trajectories. At the launch one may retain the given smooth past and interpolate to the new control over a short interval. The join at $x=0$ is smoothed in the same way. On any compact segment before blow-up, convergence of the controls in $L^1\cap L^2$ gives uniform convergence of $(x,B)$ by the integral equations and Gronwall's inequality. Thus a strict exit margin survives. The construction below realizes the resulting mean flux history in a transformed vacuum for a vacuum past. It makes no assertion about extending an arbitrary fixed microscopic state. Under $w=x/2$ the gap grows as $x^2/2$, so at some finite time $G>x/2$ and $x>1$. Over a short interval multiply $x/2$ by a smooth cutoff decreasing from one to zero. Choose the interval short enough to retain $G>x/2$ and $x>1$. During it $\dot G\ge xG-x^2/4>0$ and $\dot x=G+w-\frac x2>0$. Afterwards $w=0$ and $m=B=P(x)-G<x^2/2$; with $J=0$ the mass obeys $\dot m=-m/2$, so $\dot x=x^2/2-m$ stays positive. It is bounded below by a positive multiple of $x^2$, as in step~(iv) of the proof of Theorem~\ref{thm:jsub}, and the ray leaves the throat in a finite time. Let $\tau_e$ be the time at which the ray leaves the throat. The incident flux is made that of a unitarily transformed vacuum as follows. Let $L(\tau)=2\int_{-\infty}^\tau w$. For $\tau>\tau_e$ continue $w$ smoothly so that $L$ returns to zero and then describes one further smooth bump of compact support, whose sign, height and duration are chosen such that $\int_{\mathbb R}(e^{L}-1)\,d\tau=0$; a positive bump increases this integral and a negative one decreases it, so either sign of the required correction can be supplied. Then
\begin{equation}
U(\tau)=\tau+\int_{-\infty}^\tau\big(e^{L}-1\big),\qquad U'=e^{L}>0,\qquad -\tfrac12\{U,\tau\}=w^2-\dot w ,
\end{equation}
is an orientation-preserving diffeomorphism of the line that is the identity outside a compact interval, and the transformed vacuum of \secname~\ref{s:states} has mean incident flux $J=w^2-\dot w$. The continuation acts only after throat exit. The control along a chosen trajectory defines a prescribed incident profile.

\paragraph{Sharp protected region.} Define $\tilde P(x)=P(x)-g(-x)$ for $x<0$; condition (b) reads $B<\tilde P(x)$. For $s>\frac12$ Eq.~\eqref{j:g} has the exact solution $g_*=\frac12(s-\frac12)^2$. At $s=\frac12$, $g>g_*=0$, and local uniqueness prevents a crossing for $s>\frac12$. Since the right side of Eq.~\eqref{j:g} increases with $g$, one has $g'>s-\frac12$ there, while $g'\ge0$ for $s\le\frac12$. Hence $d\tilde P/dx=\frac12-s+g'>0$: $\tilde P$ increases with $x$ up to $\tilde P(0)=0$. Let $P_*(x)=\tilde P(x)$ for $x<0$ and $P_*(x)=P(x)$ otherwise. This function is continuous and strictly increasing. The unique root of $P_*(x_\dagger)=-\frac18$ is $x_\dagger\simeq-0.336806$, obtained by integrating Eq.~\eqref{j:y}. Lemma~\ref{lem:jB} gives $B>-\frac18$ after vacuum preparation, so Theorem~\ref{thm:jt} protects every event with $x\le x_\dagger$. Conversely, on a plateau $w=-\frac14$ starting at $\tau_i$,
\[
B(\tau)+\tfrac18=\big[B(\tau_i)+\tfrac18\big]e^{-(\tau-\tau_i)/2} .
\]
For any $x>x_\dagger$ a sufficiently long plateau gives $B<P_*(x)$. Smooth switching preserves this strict inequality, and an escaping continuation exists for a ray launched there. The launch event varies with the history.

\paragraph{Launch at a given time.} Let $T=\tau-\tau_0$ be the time elapsed since the vacuum preparation and $B_{\inf}(T)=-\frac18+(\eta+\frac18)e^{-T/2}$. By Lemma~\ref{lem:jB},
\begin{equation}
B(T)-B_{\inf}(T)=\int_0^Te^{-(T-s)/2}\big(w(s)+\tfrac14\big)^2ds\ \ge0 .
\end{equation}
Smooth ramps from $0$ to $-\frac14$ of vanishing duration, followed by a plateau, approach $B_{\inf}(T)$. For $T>0$ the infimum is not attained, because $w$ starts at zero, so that $B(T)>B_{\inf}(T)$ for every smooth history. With Theorem~\ref{thm:jt} and its strict margins, some admissible history releases a ray launched at position $x$ at time $T$ if and only if $P_*(x)>B_{\inf}(T)$. At $x=0$ this reads $T>2\ln(1+8\eta)$. The statement concerns a new launch, with the earlier history optimized as well; the ray of Corollary~\ref{cor:jvac} stays confined. No bound on the amplitude or the switching speed of the flux is assumed. As $T\to\infty$ the protected region tends to $x\le x_\dagger$.

\subsection{Further consequences}\label{j:cons}

By Theorem~\ref{thm:jt}(a), a ray at $x>0$ at $\tau_0$ can be released if and only if
\begin{equation}
x>x_c(\eta)\equiv\frac{-1+\sqrt{1+8\eta}}{2} .
\label{j:xc}
\end{equation}
With zero incident flux the separatrix between exit and nonexit at launch lies at
\begin{equation*}
x_H=\sqrt{2\eta}\,\frac{I_1(\sqrt{8\eta})}{I_0(\sqrt{8\eta})} .
\end{equation*}
To see this, set $x=-2\dot h/h$ and $z=\sqrt{8\eta}\,e^{-(\tau-\tau_0)/4}$. Then $\ddot h=mh/2$ gives the modified Bessel equation of order zero. The solution $I_0(z)$ approaches a constant, while $K_0(z)$ grows linearly in time. A larger initial $x$ at fixed positive $h$ gives a negative coefficient of $K_0$ and a finite-time zero of $h$. A smaller $x$ stays below the separatrix by comparison. On the separatrix $x>0$ tends to zero exponentially, so $G\,e^{-\int x\,d\tau}$ tends to zero and decreases strictly by Eq.~\eqref{j:gapeq}. Thus $G(\tau_0)>0$, or $x_c<x_H$. Among initially nonescaping rays the ones that can be released lie in $x_c<x\le x_H$, of width $2\eta^2+O(\eta^3)$ for small $\eta$.

\subsection{The critical rate}\label{j:rate}

Let the outgoing rate be a constant $\gamma\ge0$, so that $\dot B=w^2+\gamma w-\gamma B$, and let $P_\gamma=x^2/2+\gamma x$, $G=P_\gamma-B$. The computation of Lemma~\ref{lem:jgap} gives, exactly for every $\gamma$,
\begin{equation}
\dot G=x\,G-\Big(w-\frac x2\Big)^2-\frac12\Big(\gamma-\frac12\Big)x^2 .
\label{j:gapgamma}
\end{equation}

\paragraph{Supercritical rates.} For $\gamma\ge\frac12$ the last term is nonpositive, so $G\le0$ is invariant and Corollary~\ref{cor:jvac} holds unchanged (with $\dot x\le-\gamma x+w$).

\begin{theorem}[Subcritical rates]\label{thm:jsub}
Let $0\le\gamma<\frac12$. There are a smooth compactly supported control $w(\tau)$, vanishing for $\tau\le0$, and a neighborhood $N$ of the point $(x,B)=(0,0)$ such that every ray with data in $N$ at $\tau=0$ escapes under this same control. In particular, the ray at $x=0$ of a vacuum-prepared black hole with sufficiently small $m(0)=\eta>0$ escapes.
\end{theorem}
\begin{proof}
Let $d=\frac12-\gamma>0$ and $\nu=w-x/2$. Then
\begin{equation}
\dot x=G+d\,x+\nu,\qquad \dot G=x\,G+\tfrac12d\,x^2-\nu^2 .
\label{j:sub}
\end{equation}
\emph{Step (i).} Consider first the limiting data $x=G=0$ (that is, $\eta=0$), with $\nu=a>0$ for $0\le\tau\le1$ and $\nu=0$ afterwards. Put $x=aX$ and $G=a^2Y$. Then $\dot X=aY+dX+1$ and $\dot Y=aXY+\frac12dX^2-1$ on the first interval. In the limit $a\to0$, $X(\tau)=(e^{d\tau}-1)/d$ on the first interval. Thus $X(1)=X_1=(e^d-1)/d>0$ and $Y(1)=Y_1{}=-1+(d/2)\int_0^1X^2\,d\tau$ is finite. For $\tau>1$ the limiting system is $\dot X=dX$, $\dot Y=\frac12dX^2$, with solution $X=X_1e^{d(\tau-1)}$ and $Y=Y_1+\frac14X_1^2(e^{2d(\tau-1)}-1)$. Hence $Y/X^2\to\frac14$, and there is a time $T$ at which $Y>\frac18X^2>0$ in the limiting system. Fix such a finite $T$ before taking $a$ small. No uniformity in $d$ as $d\downarrow0$ is needed.

\emph{Step (ii).} By continuous dependence on $a$ over the compact interval $[0,T]$, there is $a>0$ for which the solution $(x_a,G_a)$ of Eq.~\eqref{j:sub} with the data and the piecewise-constant $\nu$ of step (i) satisfies the strict inequalities $x_a(T)>0$ and $G_a(T)>\frac18x_a(T)^2$. Fix this $a$. The corresponding control is the function of time $w_0(\tau)=x_a(\tau)/2+\nu(\tau)$ on $[0,T]$, which is bounded and has jumps at $\tau=0$ (from $0$ to $a$) and at $\tau=1$. Replace it by a smooth function $w_\varepsilon(\tau)$ as follows. Choose a smooth cutoff $\chi$ equal to zero on $(-\infty,0]$ and to one on $[1,\infty)$, with $0\le\chi\le1$. Near $\tau=0$ set $w_\varepsilon(\tau)=\chi(\tau/\varepsilon)\,w_0(\tau)$ for $\tau>0$ and $w_\varepsilon=0$ for $\tau\le0$. Around $\tau=1$ interpolate between smooth local extensions of the two adjacent branches of $w_0$ with a rescaled cutoff over an interval of length $\varepsilon$. These controls are uniformly bounded and differ from $w_0$ only on sets of length $O(\varepsilon)$, so $\|w_\varepsilon-w_0\|_1=O(\varepsilon)$ and $\|w_\varepsilon-w_0\|_2=O(\sqrt\varepsilon)$ on $[0,T]$. Note that it is $w$, not $\nu$, that is smoothed: $w$ is the quantity that must be smooth and vanish before the launch. Now solve $\dot x=x^2/2-B+w_\varepsilon$, $\dot B=w_\varepsilon^2+\gamma w_\varepsilon-\gamma B$ from initial data $(x,B)$ near $(0,0)$. For two controls $w_1$, $w_2$ on $[0,T]$, with solutions indexed accordingly, variation of constants gives
\[
\|B_1-B_2\|_\infty\le|B_1(0)-B_2(0)|+\big(\|w_1\|_2+\|w_2\|_2\big)\|w_1-w_2\|_2+\gamma\|w_1-w_2\|_1 .
\]
On a compact neighborhood of the reference ray $x^2/2$ is Lipschitz, and Gronwall's inequality up to the first exit from this neighborhood rules out such an exit on $[0,T]$ for sufficiently small perturbations. The control enters only through $w$ and $w^2$, so the solution on $[0,T]$ depends continuously on the initial data and on $w_\varepsilon$ in the mean-square sense, and $w_\varepsilon\to w_0$ in that sense as $\varepsilon\to0$. Fix $\varepsilon>0$ so small that $x(T)>0$ and $G(T)>\frac18x(T)^2$ hold for the data $(0,0)$. The control $w_\varepsilon$ is now a fixed function of time, and by continuity the same strict inequalities hold for all initial data in a neighborhood $N$ of $(0,0)$, which contains points with $x<0$ and $B>0$.

\emph{Step (iii).} Extend the last smooth branch of $w_\varepsilon$ a short distance past $T$, and call the extension $\bar w$. For the reference solution $x_0$ from the data $(0,0)$ use
\[
w=(1-\chi_\delta)\,\bar w+\chi_\delta\,x_0/2,\qquad \chi_\delta=\chi\big((\tau-T)/\delta\big),
\]
on $[T,T+\delta]$, and $w=x_0/2$ afterwards. This is a feedback along the reference solution itself: $(x_0,B_0)$ then solves a smooth autonomous system, and the resulting $w(\tau)$ is a smooth function of time. The right-hand sides for $(x_0,B_0)$ remain locally bounded uniformly in $\delta$, because no derivative of $w$ appears in them, so $x_0>0$ and $G>x_0^2/8$ persist over a sufficiently short transition. Along this reference trajectory $\nu=0$ after the transition. On the curve $G=qx^2$ with $0<q\le\frac14$ and $x>0$,
\[
\frac{d}{d\tau}\big(G-qx^2\big)=q(1-2q)\,x^3+d\big(\tfrac12-2q\big)x^2\ \ge0 .
\]
At $q=\frac18$ the derivative is $3x^3/32+dx^2/4>0$. Thus the region $G\ge x^2/8$, $x>0$ is invariant under this feedback. Since $\dot x\ge x^2/8+dx$, the ideal trajectory diverges in a finite time. If $x$ remained bounded, the linear equation for $G$ would keep $G$ bounded on every finite interval, which rules out any earlier obstruction. Stop this ideal feedback at a finite time $T_1$ at which $x_0>8$ and $G>x_0^2/8$. The control up to this point is a smooth function of time.

\emph{Step (iv).} For the reference trajectory set $w=\big(1-\chi((\tau-T_1)/\delta)\big)x_0/2$ until $\tau_s=T_1+\delta$, so that $0\le w\le x_0/2$. At $T_1$, $G>x_0^2/8>x_0$. Take $\delta>0$ so small that $x_0>0$ and $G>x_0$ hold throughout the cutoff, which is possible by the local boundedness used above. Along this trajectory $\dot G\ge x_0G-x_0^2/4>0$ and $\dot x_0\ge G-\gamma x_0>0$. Record this entire smooth control as a function of time and use it unchanged for all nearby data.

At the switch-off, $x_s=x(\tau_s)>0$ and $m_s=B(\tau_s)<x_s^2/2$ for the reference data. These two strict endpoint conditions persist on a neighborhood $N$ by continuous dependence on the compact interval $[0,\tau_s]$. Until the later completion set $w=0$. Then $m=m_se^{-\gamma(\tau-\tau_s)}$, and for $x\ge x_s$
\[
\dot x\ge\kappa x^2,\qquad \kappa=\frac12-\frac{\max\{m_s,0\}}{x_s^2}>0 .
\]
This inequality keeps $x\ge x_s$ and gives an exit time of at most $\tau_s+1/(\kappa x_s)$. Shrink $N$ so that $x_s$ and $\kappa$ have common positive lower bounds. One smooth completion as in \secname~\ref{j:thm}, begun after this common upper bound on the exit times, serves all these rays.
\end{proof}
\begin{corollary}[Waiting]\label{cor:jwait}
Let $0<\gamma<\frac12$. For every $\eta>0$, the ray at $x=0$ of a vacuum-prepared black hole with $m(0)=\eta$ escapes for a suitable flux that obeys the QEI. The same holds for a ray launched at any finite $x\le0$.
\end{corollary}
\begin{proof}
Keep $w=0$ after the launch. Then $B=m=\eta e^{-\gamma\tau}$, and $y=-x$ obeys $\dot y=m-y^2/2$. The half-line $y\ge0$ is invariant, because $\dot y=m>0$ at $y=0$, and $y$ stays bounded. Given $\epsilon>0$, wait until $m<\epsilon^2/4$. While $y\ge\epsilon$, $\dot y<-\epsilon^2/4$, so $y$ enters $y\le\epsilon$ in a finite time and cannot leave it. Hence $(x,B)\to(0,0)$ with $x\le0$ and $B>0$, and the ray enters the neighborhood $N$ of Theorem~\ref{thm:jsub} at some time $\tau_w$. Applying the control of the theorem from $\tau_w$ on releases it. The translated control is smooth and vanishes through $\tau_w$. Its flux obeys the QEI by the factorization in Lemma~\ref{lem:riccati}; it is the same ray throughout.
\end{proof}

The waiting argument imposes no deadline or minimum energy. At fixed $c$ it can require $m$ below the mean-field regime $c^2m\gg72$. The varied rates describe a family of equations, not a derivation of a modified physical flux.

\paragraph{A stationary diagnostic beyond leading order.} The value $\gamma=\frac12$ belongs to the leading-order throat. Its sensitivity can be illustrated in the classical Reissner--Nordstr\"om geometry with $E=M-Q>0$. With $z=r_+/Q$ one has $E=(r_+-Q)^2/2r_+$ and surface gravity $\kappa_+=(r_+^2-Q^2)/2r_+^3$, and the stationary flux of a transmitted two-dimensional conformal field is $F=K\kappa_+^2/4$. Hence
\begin{equation}
\frac{F}{\Gamma E}=\frac{(z+1)^2}{4z^5}=1-4\sqrt{\frac{2E}{Q}}+O\Big(\frac EQ\Big),\qquad \Gamma=\frac{K}{2Q^3}.
\end{equation}
This negative stationary correction cannot fix the shift of the escape threshold. A dynamical calculation must also control the time-dependent stress, ray equation and matching to the exterior.

\subsection{The same incident flux in both models}\label{j:checks}

\begin{figure}[h]
\centering
\includegraphics[width=0.6\textwidth]{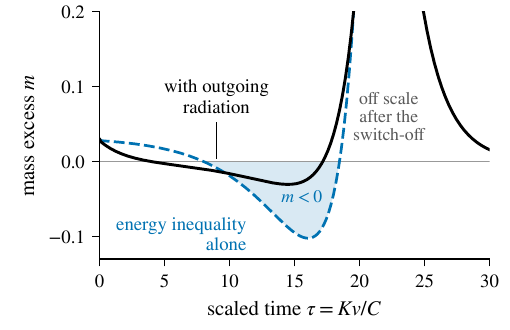}
\caption{Mass excess for the incident flux of Fig.~1(b) of the main text, with $\eta=0.03$; $m=0$ is the extremal mass. Dashed: energy inequality alone; the mass stays below extremality for approximately $8.01<\tau<18.46$ (shaded). Solid: with the outgoing radiation; the same flux lowers the mass less. The switch-off begins at $\tau=20.5$ and ends at $\tau=20.6$. The mass rises off the scale in both models.}
\label{fig:example}
\end{figure}

Figure~1(b) of the main text and Fig.~\ref{fig:example} compare Step~1 and Step~2 for one and the same incident flux $J(\tau)=w_{\rm in}^2-\dot w_{\rm in}$, that of the smooth state constructed in \secname~\ref{s:example}, with $w_{\rm in}(0)=0$. For $\eta=0.03$ and $x_0\simeq-0.246$, the ray of the model without outgoing radiation reaches $x=40$ at $\tau\simeq21.68$, while the ray of the model with backreaction remains confined. The minimal mass excesses are approximately $-0.102$ and $-0.031$, respectively. The mass parameter thus crosses extremality in both models; what the identity excludes is the escape of the light.

\subsection{Quantum expansion and the scope of the focusing argument}\label{j:focus}

\paragraph{Choice of cut.} Consider a conformal vacuum on a transmitted line with no reflecting endpoint. Take the matter entropy $S=S_{\rm out}$ of a half-line whose other endpoint is taken to infinity in the incoming vacuum coordinate, with a fixed proper ultraviolet cutoff, subtracting a cut-independent infrared constant. Hold the outgoing coordinate fixed along the ray. Write $U$ for the incoming vacuum coordinate, with $\dot U=e^{L}$ and $\dot L=2w$. The vacuum interval formula and its Weyl factors~\cite{Wall2012,AMM2019,FrankenRondeau2024} give the varying terms
\begin{equation}
S=\frac c6\,\omega-\frac{c}{12}\ln\dot U+{\rm const},\qquad \frac6c\,\dot S=\frac x2-w .
\label{j:Sdot}
\end{equation}
Here $\dot\omega=x/2$ by \secname~\ref{j:eqs}. A fixed finite endpoint $U_b$ adds $-\dot U/(U_b-U)$ to the scaled derivative. A different entropy region can therefore change the identification.

\paragraph{Affine normalization.} Write $H=H_0+(c/6)x$ for the gravitational entropy including the constant shift, and $S_{\rm gen}=H+S$. The slope is $\phi_rK/(4C)=c/6$ in the dilaton normalization of \secname~\ref{j:eqs}. For a future affine parameter $\lambda$, let $a=d\tau/d\lambda>0$ and use primes below for affine derivatives. The time $\tau$ is not an affine parameter along the outgoing ray; with $2\dot\omega=x$ one finds $\dot a=-xa$. In the convention of Ref.~\cite{Franken2026}, for $H>0$,
\begin{equation}
G=\dot x+\frac x2-w=\frac6c\,\dot S_{\rm gen},\qquad \Theta=\frac{S_{\rm gen}'}{H}=\frac{c\,a}{6H}\,G .
\label{j:Theta}
\end{equation}
The JT constraint gives $H''=-2\pi T_{\lambda\lambda}$, where $T_{\lambda\lambda}$ is the covariant null stress. Indeed $H''=-(c/6)a^2\dot m$. For cuts and states obeying the strengthened two-dimensional quantum null energy condition~\cite{Wall2012,AMM2019,FrankenRondeau2024}, define
\begin{equation}
D=2\pi T_{\lambda\lambda}-S''-\frac6c\,(S')^2\ \ge0,\qquad S_{\rm gen}''=-\frac6c\,(S')^2-D .
\end{equation}
For the conformal vacua above $D=0$~\cite{Wall2012,FrankenRondeau2024}. Substitution gives
\begin{equation}
\frac{6}{c\,a^2}\,S_{\rm gen}''=\dot G-xG=-\Big(w-\frac x2\Big)^2 ,
\end{equation}
which is Eq.~\eqref{j:gapeq}. Thus saturation concerns the matter inequality. Generally $S_{\rm gen}''<0$ even at saturation. The incident QEI alone supplies neither a choice of cut nor the entropy of a general state. Our comparison argument uses only the Riccati representation of the flux and the equations of motion. In particular the deformations with $\gamma\ne\frac12$ need not correspond to this JT matter system.

\paragraph{Conditional extension at finite radius.} To isolate the geometric correction, take a smooth radial null congruence in four-dimensional spherical Einstein gravity in the physical metric. Set $A=4\pi r^2$, $H=A/4$ in our units, and $\mathcal T=A\,\langle T^{(4)}_{\lambda\lambda}\rangle$. With zero shear and twist, Raychaudhuri's equation for $H'/H$ gives exactly
\begin{equation}
H''=\frac{(H')^2}{2H}-2\pi\mathcal T .
\end{equation}
The radial Maxwell field has zero null contraction here. Assume in addition that the integrated source $\mathcal T$ is the covariant stress of a two-dimensional conformal sector with the same affine normalization, that its entropy obeys the inequality above with $T_{\lambda\lambda}=\mathcal T$, and that $H+S$ accounts for all generalized entropy terms. Then
\begin{equation}
S_{\rm gen}''=\frac{(H')^2}{2H}-\frac6c\,(S')^2-D,\qquad H^2\,\Theta'=-\frac12\,(H'+S')^2-\Big(\frac{6H}{c}-\frac12\Big)(S')^2-HD .
\label{j:sph}
\end{equation}
Consequently $H\ge c/12$ suffices for $\Theta'\le0$ along such a spherical deformation. An initially nonpositive $\Theta$ precludes an endpoint with diverging positive generalized entropy if the hypotheses hold along the entire segment. The area identity is geometric. The matter hypotheses require separate justification in a spherical reduction with dilaton couplings, scattering or other stress components. This calculation gives neither an initial expansion at a corrected extremal surface nor a corrected evaporation law. For related focusing analyses see Refs.~\cite{Matsuo2023,Franken2026}.

\end{appendix}

\clearpage
\nocite{REVTEX42Control,apsrev42Control}
\bibliographystyle{apsrev4-2}
\bibliography{arxivNotes,refs}
\end{document}